\documentclass[aps,pre,reprint,superscriptaddress,%
  amsmath,amssymb,floatfix]{revtex4-2}

\usepackage{placeins}
\usepackage{graphicx}
\usepackage{bm}
\usepackage{booktabs}
\usepackage{microtype}
\usepackage[hidelinks]{hyperref}

\begin{document}

\title{Local Stability Does Not Guarantee Quantum Accuracy: Gaussian Caustics in
Multidimensional and Interacting Systems}

\author{Jaros{\l}aw R. Jarzynka}
\email{jaroslaw.jarzynka@fuw.edu.pl}
\affiliation{Faculty of Physics, University of
Warsaw, Pasteura 5, PL-02-093 Warsaw, Poland}

\date{November 30, 2026}

\begin{abstract}
Local-harmonic approximations offer a computationally efficient route
to quantum equilibrium statistics, but their accuracy is difficult to
assess in anharmonic, multidimensional potentials with negative curvature.
This work develops a mass-weighted tensorial extension of a renormalized
local-harmonic approximation and tests whether local Gaussian existence
implies quantitative quantum accuracy. Independent quantum references
and path-integral Monte Carlo calculations reveal substantial density
errors before the first Gaussian caustic, where the lowest
fixed-endpoint fluctuation eigenvalue vanishes. The first caustic need
not occur at a stationary point, and the geometric extent of regions
where the Gaussian is undefined need not reflect their equilibrium
occupation. Interacting electron--hole benchmarks exhibit large
pre-caustic errors even after curvature clipping. A separate, exactly
separable interacting benchmark shows that subsequent harmonic mapping
does not uniformly improve accuracy. These results establish Gaussian
existence, density accuracy, and equilibrium occupation as distinct
diagnostics of the reliability of local-harmonic approximations.
\end{abstract}

\maketitle


\section{Introduction}
\label{sec:introduction}

Local-harmonic approximations replace a potential by its quadratic
expansion around a reference configuration and integrate the resulting
Gaussian fluctuations to estimate quantum equilibrium densities
\cite{FeynmanHibbs1965,FeynmanKleinert1986,GiachettiTognetti1985,
Cuccoli1995}.
These approximations belong to a broader class of methods for nuclear
quantum effects~\cite{MarklandCeriotti2018}. Local-harmonic methods include one-dimensional and interacting
multidimensional treatments
\cite{JorishZitserman1975,JorishZitserman1976,HellsingSawadaMetiu1985},
centroid and variational effective potentials
\cite{Kleinert2009,CaoVoth1994,VothChandlerMiller1989},
and self-consistent harmonic treatments of solids
\cite{Monserrat2013,Errea2014}.
The scalar construction of Ref.~\cite{Sadhasivam2026}
distinguishes a bare local-harmonic estimate, a
\emph{renormalized pre-mapping} density that retains the
local gradient response, and a subsequent \emph{final mapping}.
We extend the pre-mapping stage through a mass-weighted spectral
factorization and test Gaussian existence and density accuracy separately.

For a constant positive-definite mass matrix $\mathsf M$,
the displacement $\mathbf u(\tau)$ of a diagonal thermal-density
path obeys fixed-endpoint conditions
$\mathbf u(0)=\mathbf u(\beta\hbar)=0$, where
$\beta=(k_{\mathrm B}T)^{-1}$.
The quadratic fluctuation operator is governed by the
mass-weighted Hessian
$W(\mathbf r)=\mathsf M^{-1/2}\nabla\nabla V(\mathbf r)\mathsf M^{-1/2}$.
The fixed-endpoint frequencies are $n\pi/(\beta\hbar)$,
$n=1,2,\ldots$.  We define the local dimensionless
stability parameter
\begin{equation}
\zeta(\mathbf r)
=\frac{\beta\hbar}{\pi}
\sqrt{\max[0,-\lambda_{\min}(W(\mathbf r))]},
\label{eq:intro_zeta}
\end{equation}
where $\lambda_{\min}(W)$ is the lowest mass-weighted curvature.
The first Gaussian zero mode appears at $\zeta(\mathbf r)=1$.
The local Gaussian exists on its first real branch for
$\zeta(\mathbf r)<1$; configurations with $\zeta(\mathbf r)\geq1$
form the \emph{Gaussian-invalid region}.
Over a domain $\Omega$, define
$\zeta_{\max}=\max_{\mathbf r\in\Omega}\zeta(\mathbf r)$;
for a periodic benchmark, $\Omega$ is its primitive cell.
The first \emph{global} caustic occurs at $\zeta_{\max}=1$.
Equivalently, $\zeta(\mathbf r)=T_c(\mathbf r)/T$, where
$T_c=\hbar\sqrt{\max[0,-\lambda_{\min}(W)]}/(\pi k_{\mathrm B})$.
The caustic belongs to the \emph{local approximation}; it is not
a singularity of the exact quantum density matrix.

Such fixed-endpoint Gaussian caustics have established
semiclassical antecedents
\cite{AnkerholdGrabert1992,WeiperAnkerholdGrabert1996,
WeiperAnkerholdGrabert1996JCP,deCarvalho2002,
Levit1978,Schulman1981,Ankerhold2007}.
They must be distinguished from periodic-fluctuation
instanton crossovers.  Whether a Gaussian exists and whether it accurately represents the
quantum position density are separate questions.

This work develops a mass-weighted tensorial extension of the
local-harmonic construction, locates the first caustic from the full
Hessian field, tests pre-caustic accuracy against independent quantum
references, and determines the quantum probability of the
Gaussian-invalid region.

The extension applies the scalar renormalized pre-mapping
response~\cite{Sadhasivam2026} mode by mode, transforming the
gradient with the same mass metric. It is exact for confining
quadratic potentials. The subsequent \emph{final harmonic mapping}
is a distinct numerical prescription, tested here in an interacting
four-coordinate model with exact normal-coordinate separation.

Periodic benchmarks first reveal density errors before the caustic.
Breaking their symmetry moves the first caustic away from stationary
points and illustrates the difference between invalid area and quantum
occupation. The separable interacting benchmark then tests final
mapping, while a central soft-Coulomb interaction tests pre-mapping
with coupled relative directions. Unequal confinement frequencies
additionally couple center-of-mass and relative motion. Finally,
bilayer-Keldysh electron--hole benchmarks compare invalid-region
occupation in a periodic model and an independently solved confined
pair. The latter is checked by two-particle path-integral Monte Carlo
(PI-QMC). Together, these tests distinguish \emph{Gaussian existence},
\emph{density accuracy}, and \emph{invalid-region occupation}.
Numerical convergence and sampling protocols are documented in the
Supplemental Material~\cite{SupplementalMaterial}.

\section{Mass-weighted tensorial local-harmonic construction}
\label{sec:theory}

We consider a $d$-dimensional quantum system with coordinates
$\mathbf r$ and a constant, symmetric positive-definite mass matrix
$\mathsf M$.  Its Hamiltonian is
\begin{equation}
\hat H
=
\frac{1}{2}
\hat{\mathbf p}^{T}
\mathsf M^{-1}
\hat{\mathbf p}
+
V(\mathbf r),
\label{eq:general_hamiltonian}
\end{equation}
at inverse temperature
$\beta=(k_{\mathrm B}T)^{-1}$.
The single-particle benchmarks below use the special case $\mathsf M=M I$.

The local-harmonic construction uses paths contributing to the
diagonal thermal density matrix, whose displacement
$\mathbf u(\tau)$ obeys fixed-endpoint conditions
$\mathbf u(0)=\mathbf u(\beta\hbar)=0$.
For the mass-weighted displacement $\mathbf w$ defined in
Eq.~\eqref{eq:mass_weighted_coordinate} below, the quadratic
fluctuation action is
\begin{equation}
S^{(2)}[\mathbf w]=\frac12\int_0^{\beta\hbar}\!d\tau\,
\left(|\dot{\mathbf w}|^2+
\mathbf w^T W(\mathbf r)\mathbf w\right),
\label{eq:gaussian_quadratic_action}
\end{equation}
subject to $\mathbf w(0)=\mathbf w(\beta\hbar)=0$;
the path-integral weight is $\exp[-S^{(2)}/\hbar]$.
The linear term from the potential gradient is treated
separately in the renormalized pre-mapping response.
We begin with the quadratic expansion of the potential
about a reference configuration $\mathbf r$,
\begin{equation}
V(\mathbf r+\mathbf u)
\simeq
V(\mathbf r)
+
\mathbf g^{T}\mathbf u
+
\frac{1}{2}
\mathbf u^{T}H\,\mathbf u,
\label{eq:local_quadratic_expansion}
\end{equation}
where
\begin{equation}
\mathbf g=\nabla V(\mathbf r),
\qquad
H=\nabla\nabla V(\mathbf r)
\label{eq:grad_hessian}
\end{equation}
are the local gradient and Hessian, respectively.

For a scalar mass the local normal modes can be obtained directly
from the Hessian.  For a general mass matrix this is no longer true.
Introducing the mass-weighted displacement
\begin{equation}
\mathbf w
=
\mathsf M^{1/2}\mathbf u
\label{eq:mass_weighted_coordinate}
\end{equation}
transforms the quadratic form into one governed by the
mass-weighted Hessian
\begin{equation}
W
=
\mathsf M^{-1/2}
H
\mathsf M^{-1/2}.
\label{eq:mass_weighted_hessian}
\end{equation}
We diagonalize
\begin{equation}
W
=
R\,
\mathrm{diag}
\left(
\Lambda_1,\ldots,\Lambda_d
\right)
R^{T},
\label{eq:mass_weighted_spectral}
\end{equation}
where $R$ is orthogonal and the $\Lambda_a$ are the mass-weighted
local curvatures.  Equivalently, they are the generalized
eigenvalues of
\begin{equation}
H\mathbf v_a
=
\Lambda_a
\mathsf M\mathbf v_a .
\label{eq:generalized_eigenproblem}
\end{equation}
For a scalar mass,
\begin{equation}
\mathsf M=M I
\qquad\Longrightarrow\qquad
\Lambda_a=\frac{\kappa_a}{M},
\label{eq:scalar_mass_limit}
\end{equation}
where $\kappa_a$ denotes an ordinary Hessian eigenvalue.  Thus the
present formulation contains the scalar-mass construction as a
special case rather than replacing it by a different approximation.

The response factor below is fixed by an exact harmonic
reference.  For one mass-weighted harmonic mode with
frequency $\omega$, the quantum thermal variance is
$\hbar\coth(\beta\hbar\omega/2)/(2\omega)$.
A Gaussian density with quadratic coefficient
$\beta\omega^2\Xi/2$ has variance
$(\beta\omega^2\Xi)^{-1}$.  Requiring equality gives
$\Xi=\tanh a/a$, where $a=\beta\hbar\omega/2$.

For a positive mass-weighted curvature,
\begin{equation}
\Lambda_a>0,
\qquad
\omega_a=\sqrt{\Lambda_a},
\qquad
\xi_a=
\frac{\beta\hbar\omega_a}{2},
\label{eq:positive_mode_definitions}
\end{equation}
we define the spectral response
\begin{equation}
\Xi_a
=
\frac{\tanh\xi_a}{\xi_a}.
\label{eq:Xi_positive}
\end{equation}
The corresponding matrix function is
\begin{equation}
\Xi_\beta(W)
=
R\,
\mathrm{diag}
\left(
\Xi_1,\ldots,\Xi_d
\right)
R^{T}.
\label{eq:Xi_tensor}
\end{equation}
The linear term must be transformed consistently with the quadratic
one.  Since
$\mathbf u=\mathsf M^{-1/2}\mathbf w$, its mass-weighted form is
\begin{equation}
\widetilde{\mathbf g}
=
\mathsf M^{-1/2}\mathbf g.
\label{eq:mass_weighted_gradient}
\end{equation}
The linear term shifts the center of each local quadratic mode.
The scalar renormalized pre-mapping formula therefore includes a
second response function, $(\Xi-1)/\Lambda$, multiplying the squared
mass-weighted gradient. We define
\begin{equation}
\Phi_\beta(\Lambda_a)
=
\frac{\Xi_a-1}{\Lambda_a},
\label{eq:Phi_scalar}
\end{equation}
with the finite zero-curvature limit
\begin{equation}
\Phi_\beta(0)
=
-\frac{\beta^2\hbar^2}{12}.
\label{eq:Phi_zero_limit}
\end{equation}
Its matrix form is
\begin{equation}
\Phi_\beta(W)
=
R\,
\mathrm{diag}
\left[
\Phi_\beta(\Lambda_1),
\ldots,
\Phi_\beta(\Lambda_d)
\right]
R^{T}.
\label{eq:Phi_tensor}
\end{equation}

Transforming the gradient contribution back to the original
coordinates defines
\begin{equation}
\mathcal F_\beta(H,\mathsf M)
=
\mathsf M^{-1/2}
\Phi_\beta(W)
\mathsf M^{-1/2}.
\label{eq:F_tensor}
\end{equation}
For $\mathsf M=M I$, Eq.~\eqref{eq:F_tensor} reduces mode by mode to
the scalar-mass expression
\begin{equation}
F_\beta(\kappa_a)
=
\frac{\Xi_a-1}{\kappa_a},
\label{eq:F_scalar}
\end{equation}
with
\begin{equation}
F_\beta(0)
=
-\frac{\beta^2\hbar^2}{12M}.
\label{eq:F_zero_limit}
\end{equation}
The limit is fixed analytically rather than by a numerical
curvature cutoff: $\tanh a/a=1-a^2/3+O(a^4)$, with
$a^2=(\beta\hbar)^2\kappa/(4M)$, gives
$(\Xi-1)/\kappa\to-\beta^2\hbar^2/(12M)$.
These are the forms used in the scalar-mass benchmarks below.

The resulting mass-weighted tensorial starting-point
local-harmonic (SPLH) density is
\begin{equation}
\begin{aligned}
P_{\rm SPLH}(\mathbf r)
\propto{}&
\sqrt{\det\Xi_\beta(W)}
\\
&\times
\exp\!\left\{
-\beta
\left[
V(\mathbf r)
+
\frac{1}{2}
\mathbf g^{T}
\mathcal F_\beta(H,\mathsf M)
\mathbf g
\right]
\right\}.
\end{aligned}
\label{eq:tensorial_SPLH_density}
\end{equation}
Equivalently,
\begin{equation}
\mathbf g^{T}
\mathcal F_\beta(H,\mathsf M)
\mathbf g
=
\widetilde{\mathbf g}^{T}
\Phi_\beta(W)
\widetilde{\mathbf g}.
\label{eq:gradient_equivalence}
\end{equation}
Both the Hessian and gradient must be mass weighted: transforming
only the Hessian preserves the stability boundary but gives an
inconsistent density.

Let $W=R\,\mathrm{diag}(\Lambda_1,\ldots,\Lambda_d)R^T$,
$\mathbf y=R^T\mathbf w$, and
$\mathbf f=R^T\widetilde{\mathbf g}$.
The local quadratic form is
\begin{equation}
V_{\rm loc}=V(\mathbf r)+\sum_a
\left(f_a y_a+\frac12\Lambda_a y_a^2\right).
\label{eq:local_normal_mode_factorization}
\end{equation}
The construction uses only the local jet
$(V,\widetilde{\mathbf g},W)$ and applies the scalar
renormalized pre-mapping response independently to the
mass-weighted modes, without higher derivatives or nonlocal terms.
Agreement with the product of scalar weights for every separable
potential, together with orthogonal covariance in mass-weighted
coordinates, fixes the density weight within this local-jet class,
up to a position-independent factor.
For any local jet, the globally confining separable potential
$V_{\rm sep}(\mathbf y)=V_0+\sum_a
[f_a y_a+\frac12\Lambda_a y_a^2+c_a y_a^4]$ with $c_a>0$
realizes the same value, gradient and Hessian at $\mathbf y=0$.
Scalar factorization fixes the weight of this separable potential.
Because the candidate formula depends only on the local jet, the
same weight must apply at the corresponding point of the original
coupled potential. Orthogonal covariance then yields
Eq.~\eqref{eq:mode_factorized_SPLH}.
Degenerate eigenspaces cause no ambiguity because the spectral
response is scalar within each such eigenspace.
At fixed temperature and masses, separable potentials can realize
common local jets. The resulting overlaps constrain the remaining
multiplicative constant to be independent of the potential;
it cancels upon normalization.
Higher-derivative and nonlocal functionals form distinct classes.
Applying the one-dimensional renormalized pre-mapping response
to the independent quadratic sectors gives
\begin{equation}
\begin{aligned}
&\prod_a\sqrt{\Xi_a}\,
\exp\!\left[-\frac{\beta}{2}\sum_a
f_a^2\Phi_\beta(\Lambda_a)\right]
\\
&\qquad =
\sqrt{\det\Xi_\beta(W)}\,
\exp\!\left[-\frac{\beta}{2}
\widetilde{\mathbf g}^{T}\Phi_\beta(W)
\widetilde{\mathbf g}\right],
\end{aligned}
\label{eq:mode_factorized_SPLH}
\end{equation}
which yields Eq.~\eqref{eq:tensorial_SPLH_density}.
The constant Jacobian of $\mathbf u\mapsto\mathbf w$ is absorbed
into normalization. Supplemental Sec.~S9
\cite{SupplementalMaterial} identifies the one-dimensional
limit with the renormalized pre-mapping stage of
Ref.~\cite{Sadhasivam2026}.

The formulation is invariant under nonsingular constant linear
changes of coordinates.  For a nonsingular transformation
$\mathbf r=A\mathbf q$, the transformed objects are
$\mathsf M_q=A^T\mathsf M A$, $H_q=A^T H A$, and
$\mathbf g_q=A^T\mathbf g$.  Defining
$O=\mathsf M^{1/2}A\mathsf M_q^{-1/2}$ gives $O^T O=I$ and
\begin{equation}
W_q=O^T W O,\qquad
\widetilde{\mathbf g}_q=O^T\widetilde{\mathbf g}.
\label{eq:linear_coordinate_invariance}
\end{equation}
Consequently, $\det\Xi_\beta(W)$ and
$\widetilde{\mathbf g}^{T}\Phi_\beta(W)
\widetilde{\mathbf g}$ are invariant, while the probability density transforms with the constant
Jacobian $|\det A|$.
The constant-mass formulation applies under constant linear
coordinate changes; nonlinear changes generally produce
position-dependent kinetic metrics.

Equation~\eqref{eq:tensorial_SPLH_density} gives the pre-mapping
position density for coupled coordinates when the local weight exists
and is normalizable.
Its curvature prefactor is $[\det\Xi_\beta(W)]^{1/2}$.
For $k=V'(x)/M$ and $\omega^2=V''(x)/M$, it reduces in
one dimension to Ref.~\cite{Sadhasivam2026}; the
term-by-term derivation and implementation test are in the
Supplemental Material~\cite{SupplementalMaterial}.
The source data distinguish the bare, renormalized, and final mapped
stages. We reconstruct and test the deposited final-stage curves in
Sec.~\ref{sec:exact4d_mapping}
\cite{Sadhasivam2026,SadhasivamData2026,SupplementalMaterial}.

\begin{figure*}[tb]
\centering
\includegraphics[width=0.96\textwidth]{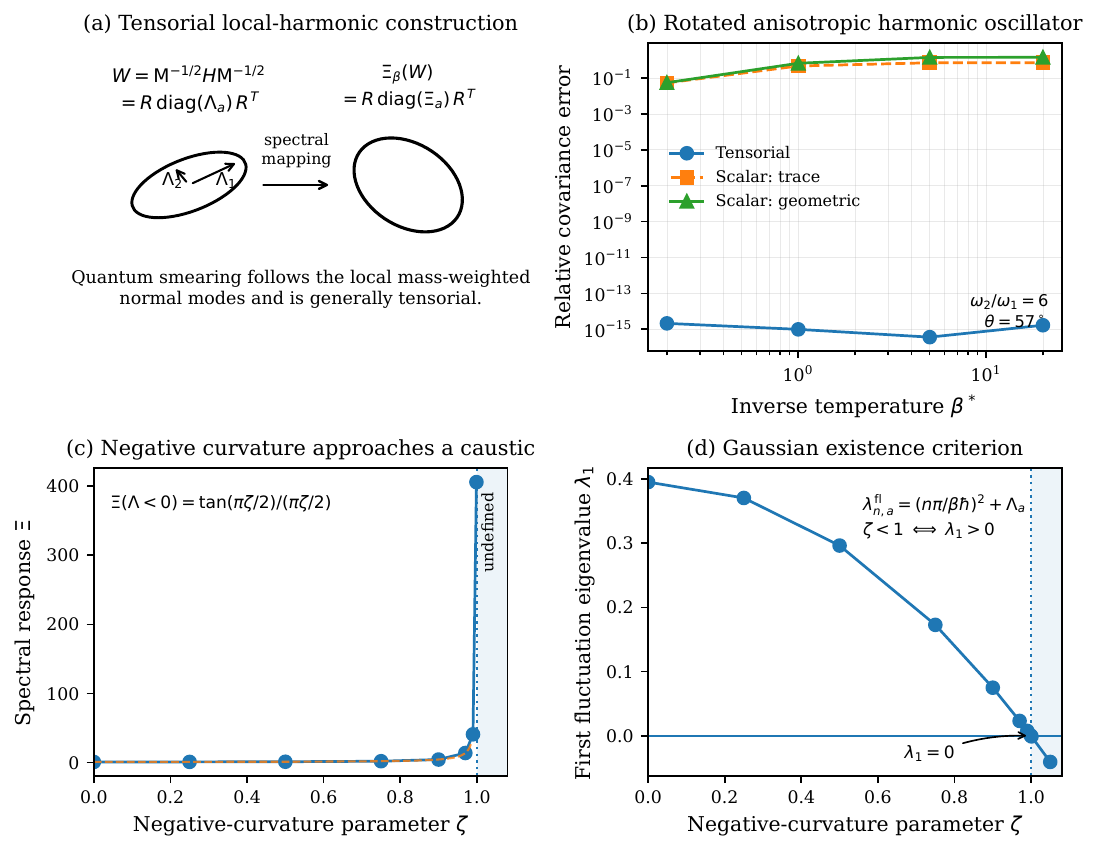}
\caption{%
Tensorial local-harmonic construction and the local Gaussian caustic.
(a) Spectral construction of the multidimensional response tensor: the local
mass-weighted Hessian is diagonalized into its normal modes and the quantum
response is applied mode by mode.
(b) Validation for a rotated anisotropic harmonic oscillator with
$\omega_2/\omega_1=6$ and rotation angle $57^\circ$.  The plotted quantity
is the relative Frobenius covariance error.  The tensorial construction
reproduces the exact quantum covariance to numerical roundoff.  The two
comparison curves are the diagnostic trace and geometric-mean scalarizations
$\bar\Xi_{\rm tr}=\tfrac12\operatorname{tr}\Xi$ and
$\bar\Xi_{\rm gm}=\sqrt{\det\Xi}$ defined in the text; they develop
order-unity errors in the low-temperature regime.
(c) For a negative-curvature mode, the spectral response
$\Xi=\tan(\pi\zeta/2)/(\pi\zeta/2)$ grows and diverges as the first caustic
is approached from below.
(d) The same caustic corresponds to the vanishing of the lowest Gaussian
fluctuation eigenvalue: the local quadratic Gaussian is well defined for
$\zeta<1$, develops a zero mode at $\zeta=1$, and is undefined beyond the
caustic.
}
\label{fig:tensorial}
\end{figure*}

For a globally quadratic potential with a positive-definite
mass-weighted Hessian, Eq.~\eqref{eq:tensorial_SPLH_density}
reproduces the exact quantum Gaussian density.  In this case $W$ is
spatially constant, so $[\det\Xi_\beta(W)]^{1/2}$ is absorbed into the
global normalization; the harmonic benchmark therefore tests the
tensorial exponent and covariance, while the prefactor for spatially
varying $W$ is fixed independently by the normal-mode factorization in
Eq.~\eqref{eq:mode_factorized_SPLH}.  In the scalar-mass limit the
harmonic test includes the rotated anisotropic oscillator shown in
Fig.~\ref{fig:tensorial}, for which $\omega_2/\omega_1=6$ and the
principal axes are rotated by $57^\circ$.  For comparison we use two
explicitly defined diagnostic scalarizations of the same response tensor,
not additional approximations attributed to Ref.~\cite{Sadhasivam2026}:
$\Xi_\beta(W)\mapsto\bar\Xi_{\rm tr}I$ with
$\bar\Xi_{\rm tr}=\tfrac12\operatorname{tr}\Xi_\beta(W)$, and
$\Xi_\beta(W)\mapsto\bar\Xi_{\rm gm}I$ with
$\bar\Xi_{\rm gm}=\sqrt{\det\Xi_\beta(W)}$.  In this two-dimensional
scalar-mass harmonic test the corresponding covariance is
$\Sigma_{\rm sc}=(\beta\,\bar\Xi H)^{-1}$.  Figure~\ref{fig:tensorial}(b)
plots the relative Frobenius covariance error
$\|\Sigma-\Sigma_{\rm ex}\|_F/\|\Sigma_{\rm ex}\|_F$.
The tensorial covariance error remains at numerical roundoff,
$\lesssim2.2\times10^{-15}$, whereas these two scalarizations develop
order-unity errors in the quantum regime.

A scalar response reproduces the full harmonic covariance
only when all mass-weighted mode factors coincide:
\begin{equation}
\Xi_\beta(W)
\propto I.
\label{eq:scalar_mapping_condition}
\end{equation}

\subsection{Negative curvature and the local Gaussian caustic}
\label{sec:negative_curvature}

Negative curvature does not itself invalidate the Gaussian.
Analytic continuation of the positive-curvature response replaces
$\tanh$ by $\tan$ on the first real branch. Its first pole coincides
with a Dirichlet zero mode.
Clipping the curvature to zero defines a different numerical
prescription.  For a negative mass-weighted mode,
\begin{equation}
\Lambda_a<0,
\qquad
\nu_a=\sqrt{-\Lambda_a},
\qquad
\eta_a=
\frac{\beta\hbar\nu_a}{2},
\label{eq:negative_mode_definitions}
\end{equation}
analytic continuation of the positive-curvature response gives
\begin{equation}
\Xi_a
=
\frac{\tan\eta_a}{\eta_a}.
\label{eq:Xi_negative}
\end{equation}
Along the branch continuously connected to $\eta_a=0$, the first
singularity of Eq.~\eqref{eq:Xi_negative} is encountered at
$\eta_a=\pi/2$.  The local Gaussian-existence branch therefore requires
\begin{equation}
\eta_a<\frac{\pi}{2}.
\label{eq:eta_caustic_condition}
\end{equation}

The Gaussian fluctuation operator gives the same condition.  In mass-weighted coordinates the quadratic fluctuation
action is governed by
$-\partial_\tau^2+W$.  For fixed-endpoint fluctuations its
eigenvalues are
\begin{equation}
\lambda_{n,a}
=
\left(
\frac{n\pi}{\beta\hbar}
\right)^2
+
\Lambda_a,
\qquad
n=1,2,\ldots .
\label{eq:fluctuation_eigenvalues}
\end{equation}
The mass dependence is contained entirely in $W$.  The Gaussian integral exists only if
every fluctuation eigenvalue is positive.  Since the lowest
fixed-endpoint mode is $n=1$, the local existence criterion is
\begin{equation}
\Lambda_a
>
-
\left(
\frac{\pi}{\beta\hbar}
\right)^2.
\label{eq:curvature_existence_condition}
\end{equation}

It is convenient to express this condition through the dimensionless
negative-curvature parameter
\begin{equation}
\zeta_a
=
\frac{\beta\hbar}{\pi}
\sqrt{\max(0,-\Lambda_a)},
\qquad
\zeta
=
\max_a\zeta_a .
\label{eq:zeta_definition}
\end{equation}
The three regimes are therefore
\begin{equation*}
\begin{aligned}
\zeta &<1:
&&\text{local Gaussian well defined},\\
\zeta &=1:
&&\text{first zero mode (caustic)},\\
\zeta &>1:
&&\text{local Gaussian undefined}.
\end{aligned}
\end{equation*}
Throughout this work, unless explicitly qualified otherwise, ``caustic''
refers to this local fixed-endpoint Gaussian zero mode, computed with
the Hessian evaluated at the reference configuration.
Caustics associated with conjugate points of full
nonquadratic stationary paths arise from a different
fluctuation problem, discussed in
Sec.~\ref{sec:crossover_comparison}.

Since
\begin{equation}
\eta_a
=
\frac{\pi}{2}\zeta_a,
\label{eq:eta_zeta_relation}
\end{equation}
the divergence of Eq.~\eqref{eq:Xi_negative} at $\zeta_a=1$ is
identical to the vanishing of the first fluctuation eigenvalue in
Eq.~\eqref{eq:fluctuation_eigenvalues}.

In the scalar-mass limit,
$\Lambda_a=\kappa_a/M$, so
Eq.~\eqref{eq:zeta_definition} reduces exactly to
\begin{equation}
\zeta_a
=
\frac{\beta\hbar}{\pi}
\sqrt{
\frac{\max(0,-\kappa_a)}{M}
},
\label{eq:zeta_scalar_limit}
\end{equation}
which is the form used in the single-particle benchmarks.
Figure~\ref{fig:tensorial} verifies the zero-mode correspondence
numerically: the lowest fluctuation eigenvalue changes sign between
$\zeta=0.999$ and $1.001$.

For negative curvature, the \emph{formally analytically continued}
renormalized and mapped expressions contain
$\Xi=\tan\eta/\eta$, whose first pole is at $\eta=\pi/2$.
The bare expression instead contains the Dirichlet determinant
$[\sin(2\eta)/(2\eta)]^{-1/2}$, with its first singularity
at the same point.  The common boundary is the first zero mode of the unmodified
Gaussian; the formally continued scalar expressions become singular
there.
Curvature clipping removes the tangent pole from the
numerically reconstructed final mapping. Its accuracy
is tested independently.  The scalar derivation and a regression check at the asymmetric off-stationary caustic
are given in the Supplemental Material~\cite{SupplementalMaterial}.

Thus $\zeta$ determines local Gaussian existence, not
quantitative density accuracy:
\[
\boxed{
\zeta<1
\;\not\Rightarrow\;
\text{quantitative accuracy}
}
\]
is the central distinction examined in the remainder of this work.
Sections~\ref{sec:precaustic}--\ref{sec:pimc} show that quantitative
errors can develop while the local Gaussian remains mathematically
well defined, and that the first caustic need not coincide with a
stationary point of the underlying potential.

\subsection{Relation to the periodic instanton crossover}
\label{sec:crossover_comparison}

The caustic defined by the $\zeta=1$ condition should be
distinguished from the familiar crossover temperature of periodic
instanton theory.  The distinction follows from the boundary
conditions imposed on the imaginary-time fluctuations.

A diagonal density-matrix element
$\rho_\beta(\mathbf r,\mathbf r)$ admits a fixed-endpoint path-integral
representation.  The corresponding Gaussian fluctuation modes are
of Dirichlet type, with frequencies
$n\pi/(\beta\hbar)$, $n=1,2,\ldots$, as in
Eq.~\eqref{eq:fluctuation_eigenvalues}.  For a particular
negative-curvature mode of magnitude $\nu$, the first fixed-endpoint
zero mode therefore occurs at
\begin{equation}
\beta\hbar\nu=\pi .
\label{eq:dirichlet_caustic}
\end{equation}
A periodic imaginary-time orbit, by contrast, is expanded in
Matsubara frequencies $2\pi n/(\beta\hbar)$, and the corresponding
instanton crossover for the same mode is
\begin{equation}
\beta\hbar\nu=2\pi
\label{eq:periodic_crossover}
\end{equation}
\cite{Miller1975,Affleck1981,Gillan1987,Hanggi1990,Richardson2018}.  Thus, for
the same negative-curvature
frequency $\nu$,
\begin{equation}
T_c^{\mathrm{fixed}}
=
\frac{\hbar\nu}{\pi k_{\mathrm B}}
=
2T_c^{\mathrm{inst}} .
\label{eq:factor_two}
\end{equation}

These are different boundary-value problems.  Substituting the familiar
periodic-instanton thermal scale directly into a diagonal-density-matrix
stability test changes the boundary conditions of the fluctuation problem.
The factor-of-two relation in Eq.~\eqref{eq:factor_two} is therefore a
mode-specific clarification.  In a spatially varying multidimensional landscape, the first global
caustic is controlled by the most negative eigenvalue of the local
mass-weighted Hessian over the configuration space. Its location
need not be stationary, and its mode need not be the one that
controls the conventional instanton crossover.  The periodic-instanton crossover therefore cannot be
transferred directly as a global existence criterion for the present
starting-point Gaussian construction, even though the two conditions
coincide in form up to the boundary-condition factor
\cite{RichardsonAlthorpe2009,Kastner2014}.

The fixed-endpoint spectrum in
Eq.~\eqref{eq:fluctuation_eigenvalues} is the same one that controls
caustics in semiclassical treatments of the thermal density matrix
near a barrier top \cite{WeiperAnkerholdGrabert1996}.  The two
constructions are not identical: those analyses expand about true,
bifurcating classical paths of the inverted potential, whereas
Eq.~\eqref{eq:tensorial_SPLH_density} evaluates the Hessian at the
reference configuration. They coincide for a parabolic barrier
but differ in general.

\section{Quantum references and separation of errors}
\label{sec:exact_reference}

The quadratic fluctuation operator determines Gaussian existence.
To assess SPLH accuracy independently of numerical errors, we use
three reference levels:
\begin{center}
\emph{continuum quantum mechanics}
$\;\longrightarrow\;$ \emph{exact finite-$P$ quantum statistics}
$\;\longrightarrow\;$ \emph{PI-QMC}.
\end{center}
The continuum-to-finite-$P$ difference measures imaginary-time
discretization error; the finite-$P$-to-PI-QMC difference measures
sampling error.  The direct comparison
of SPLH with continuum quantum mechanics measures the error of the
approximation under study.  These comparisons use the same potential,
temperature, and position observables at each level.

\subsection{Continuum periodic quantum reference}
\label{sec:bz_reference}

For a periodic one-particle Hamiltonian, the continuum thermal
reference is constructed by diagonalizing the Bloch Hamiltonian on a
converged plane-wave basis and averaging over the complete
Brillouin zone.  For Bloch eigenstates
$\psi_{n\mathbf k}$ with energies $E_{n\mathbf k}$,
the normalized position density in a primitive cell $\mathcal A$ is
\begin{equation}
P_{\mathrm{ex}}(\mathbf r;\beta)
=\frac{
\int_{\mathrm{BZ}}d\mathbf k\sum_n
e^{-\beta E_{n\mathbf k}}|\psi_{n\mathbf k}(\mathbf r)|^2
}{
\int_{\mathcal A}d\mathbf r'
\int_{\mathrm{BZ}}d\mathbf k\sum_n
e^{-\beta E_{n\mathbf k}}|\psi_{n\mathbf k}(\mathbf r')|^2
}.
\label{eq:exact_position_density}
\end{equation}
This is the thermal reference for the infinite periodic system,
rather than a calculation restricted to one Bloch sector.
Basis and Brillouin-zone convergence are checked independently of
the SPLH calculation.  Details and numerical tolerances appear
in the Supplemental Material~\cite{SupplementalMaterial}.

\subsection{Exact finite-$P$ reference and PI-QMC}
\label{sec:finiteP_reference}

At $P$ imaginary-time slices, $\tau=\beta/P$, the primitive
symmetrized transfer operator is
$B_\tau=e^{-\tau\hat V/2}e^{-\tau\hat T}
e^{-\tau\hat V/2}$.  Its normalized thermal position density
is obtained from the diagonal of $B_\tau^P$.  We evaluate the
corresponding periodic transfer problem deterministically and
compare it with PI-QMC sampling of the \emph{same} discretized
ring-polymer action
\cite{ChandlerWolynes1981,Ceperley1995}.  The path is closed in the
infinite covering space; periodic reduction is applied to position
observables, not to kinetic differences between neighboring beads.

The deterministic finite-$P$ reference separates Trotter error from
PI-QMC sampling error. The interacting benchmarks use continuum
spectral references for separable and coupled four-coordinate
Hamiltonians, with independent two-particle PI-QMC checks where
specified.

\subsection{Density error and uncertainty}
\label{sec:density_metric}

For normalized position densities, the primary error measure is
\begin{equation}
D_{L^1}(P,Q)=\int d\mathbf r\,|P(\mathbf r)-Q(\mathbf r)|.
\label{eq:L1_continuous}
\end{equation}
The integration domain is a primitive cell for the periodic systems
and the full relevant configuration space for a bound pair.
A histogram comparison uses the exact reference probability
integrated over each sample bin.  This avoids the quadrature error that can arise when a narrow
reference density is evaluated only at bin centers.  Invalid-region occupation is measured separately. No
smooth-observable Trotter scaling law is assumed for its
threshold estimator.

\subsection{Numerical controls}
\label{sec:numerical_details}

Reference diagonalizations, finite-$P$ convergence, Monte Carlo
autocorrelation, and uncertainty estimates are tested independently.
Chain means are the statistical observations when reporting
confidence intervals, and the null distribution of a histogram
$L^1$ statistic is obtained by resampling whole independent-chain
residuals.  Convergence grids, transfer-matrix representations,
periodic-coordinate conventions, chain lengths, and validation
protocols are documented in the Supplemental Material
\cite{SupplementalMaterial}.

\section{Quantitative breakdown before the Gaussian caustic}
\label{sec:breakdown}

We test SPLH accuracy against an independent exact periodic
quantum reference.  In dimensionless units, with
$M=\hbar=V_0=|\mathbf G_j|=1$, the potential is
\begin{equation}
V(\mathbf r)
=
3-\sum_{j=1}^{3}
\cos(\mathbf G_j\!\cdot\!\mathbf r),
\qquad
\mathbf G_1+\mathbf G_2+\mathbf G_3=0.
\label{eq:triangular-potential}
\end{equation}
The potential ranges from $V_{\min}=0$ to $V_{\max}=4.5$.
At a minimum the Hessian eigenvalues are $(3/2,3/2)$, whereas at a
saddle they are $(-3/2,1/2)$.  Negative local curvature is therefore
common: approximately $76.6\%$ of the primitive cell contains at
least one negative Hessian eigenvalue.  A direct scan of the full
Hessian field over the primitive cell, refined through $2048^2$ points
and checked by continuous optimization, gives
$\kappa_{\min}^{\rm global}=-1.5000000$ and locates this global
minimum at the three symmetry-related saddles.  In this symmetric benchmark, a stationary-point analysis therefore
locates the first global caustic. This coincidence is lost when
symmetry is broken in Sec.~\ref{sec:offstationary}.

As shown in Sec.~\ref{sec:negative_curvature}, negative curvature
alone does not invalidate the local quadratic Gaussian.  The first
caustic is reached only when the most negative local curvature
saturates Eq.~\eqref{eq:curvature_existence_condition}.  For the
present potential this gives
\begin{equation}
\beta_c
=
\frac{\pi}{\sqrt{3/2}}
=
2.565099660\ldots .
\label{eq:triangular-caustic}
\end{equation}
Thus, for $\beta<\beta_c$, the local Gaussian is mathematically
well defined throughout the primitive cell.  The question is whether
it remains quantitatively accurate all the way to this boundary.

\subsection{Accuracy deteriorates before local Gaussian existence is lost}
\label{sec:precaustic}

Figure~\ref{fig:before-caustic}(a) shows the SPLH potential-energy
error as the caustic is approached from the high-temperature side.
All quantitative values are evaluated against the exact
Brillouin-zone-averaged infinite-periodic quantum reference defined
in Sec.~\ref{sec:bz_reference}.  Thirteen Brillouin-zone-exact anchor
points are shown between $\beta=0.50$ and $2.54$, with increased
resolution near the first caustic.

At high temperature the SPLH result lies close to the exact quantum
value.  On cooling, however, the signed error is nonmonotonic and
passes through zero near $\beta\simeq1.9$ before changing sign and
rising rapidly.  The near-zero error at that intermediate temperature
is therefore a fortuitous cancellation rather than evidence for a
controlled accuracy domain: neighboring state points on the same
pre-caustic branch already show appreciably different errors.  At
\begin{equation}
\beta=2.5,
\qquad
\zeta_{\max}=0.974621<1,
\label{eq:beta25_zeta}
\end{equation}
the exact Brillouin-zone potential energy is
$\langle V\rangle_{\mathrm{ex}}=0.7129518184$, whereas the SPLH
approximation gives
$\langle V\rangle_{\mathrm{SPLH}}=0.8369756042$.  The corresponding
relative error is
\begin{equation}
\frac{
\langle V\rangle_{\mathrm{SPLH}}
-
\langle V\rangle_{\mathrm{ex}}
}{
\langle V\rangle_{\mathrm{ex}}
}
=
+17.40\%.
\label{eq:triangular-energy-error}
\end{equation}
The energy difference at this state point (independent of the energy zero) is
$\langle V\rangle_{\mathrm{SPLH}}-\langle V\rangle_{\mathrm{ex}}
=0.1240237858$.  Here and below the quoted relative potential-energy
percentages use the fixed convention $V_{\min}=0$.  They are useful as a
common plotting scale for this benchmark but are not invariant under an
additive shift $V\to V+C$; the absolute difference in $\langle V\rangle$
and the normalized-density comparison below are invariant under the same
shift.
The approximation therefore has a substantial energy error even
before the first caustic.

For scale, we also evaluate the ordinary classical Boltzmann ensemble
for the same periodic Hamiltonian by direct primitive-cell quadrature,
without Monte Carlo sampling.  At $\beta=2.5$ it gives
$\langle V\rangle_{\rm cl}=0.4384459786$, corresponding, under the same
fixed $V_{\min}=0$ convention, to a $-38.50\%$ error relative to the exact
quantum value.  Thus SPLH
substantially improves on the classical positional ensemble at this
state point---reducing the absolute energy error by a factor of about
$2.21$---but the condition $\zeta_{\max}<1$ still does not certify
quantitative accuracy.  The same classical baseline is shown in
Fig.~\ref{fig:before-caustic}(a).

The equilibrium density shows a similar loss of accuracy.
Using the $L^1$ metric defined in Eq.~\eqref{eq:L1_continuous},
the fine-grid density discrepancy at $\beta=2.5$ is
\begin{equation}
D_{L^1}
\left(
P_{\mathrm{SPLH}},
P_{\mathrm{ex}}
\right)
=
0.11747 .
\label{eq:triangular-density-error}
\end{equation}
A $16\times16$ integrated-bin comparison gives
$D_{L^1}=0.11505$, while fine-grid evaluation gives the
value in Eq.~\eqref{eq:triangular-density-error}.
The two values measure discrepancies at different spatial
resolutions.
Clipping negative Hessian eigenvalues in both spectral
responses lowers the fine-grid error to $0.07264$ but does
not eliminate it or change the zero-mode boundary of the
unmodified Gaussian (Supplemental Sec.~S1).
Figure~\ref{fig:before-caustic}(b) displays the original
finite-bin density comparison. The discrepancy is present
in the equilibrium distribution, not only in energy.

\subsection{The discrepancy is not a finite-\texorpdfstring{$P$}{P} artifact}
\label{sec:precaustic_finiteP}

The deterministic finite-$P$ reference introduced in
Sec.~\ref{sec:finiteP_reference} allows us to separate the SPLH
approximation error from imaginary-time discretization effects.
At $\beta=2.5$ and $P=64$, the exact primitive result is
\begin{equation}
\langle V\rangle_{P=64}
=
0.7128065412 ,
\label{eq:triangular_P64_energy}
\end{equation}
corresponding to a relative finite-$P$ bias
\begin{equation}
\frac{
\langle V\rangle_{P=64}
-
\langle V\rangle_{\mathrm{ex}}
}{
\langle V\rangle_{\mathrm{ex}}
}
=
-0.02038\%.
\label{eq:triangular-trotter-error}
\end{equation}

\begin{figure*}[tb]
\centering
\includegraphics[width=0.96\textwidth]{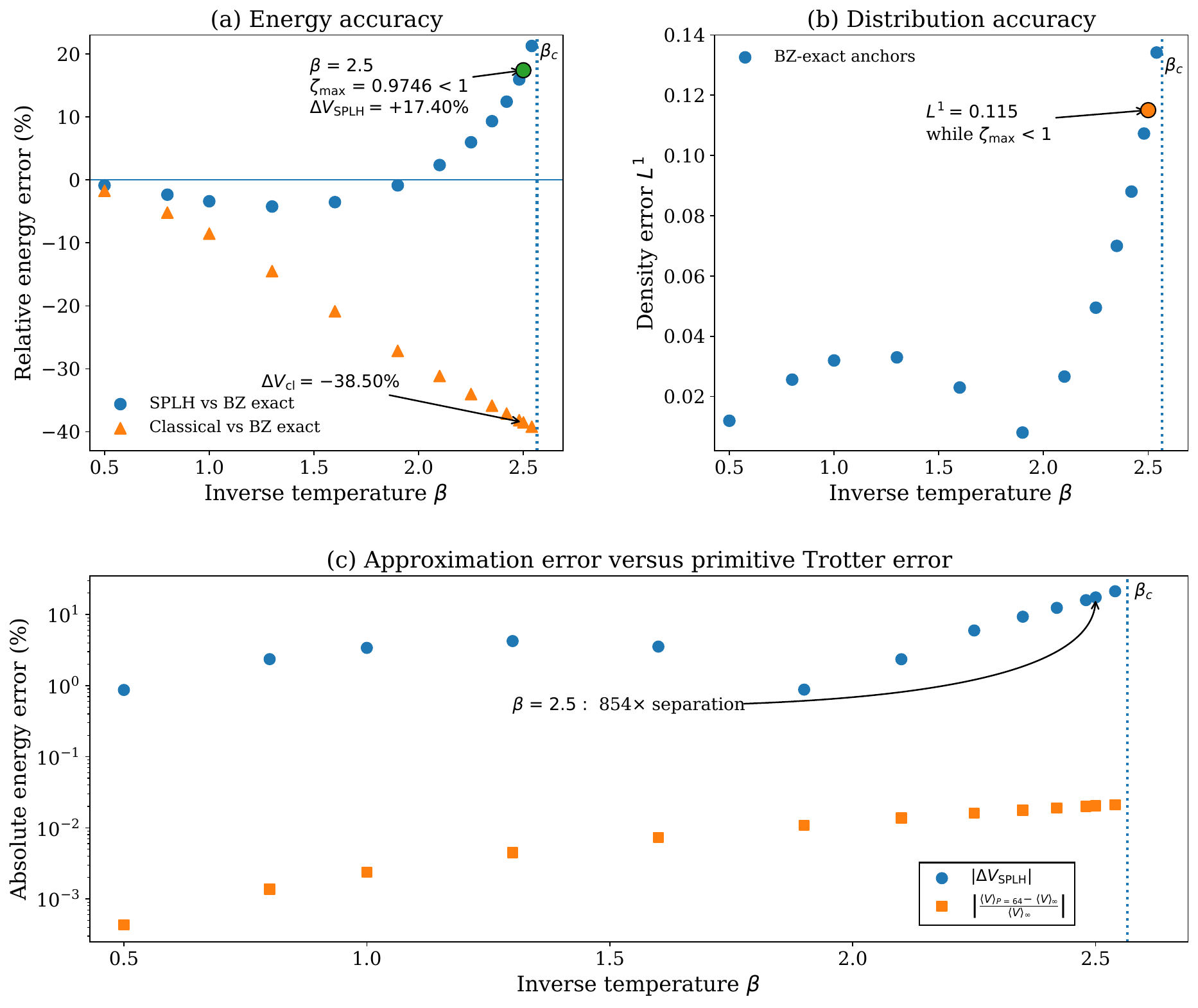}
\caption{%
Quantitative local-harmonic failure precedes the Gaussian caustic.
(a) Relative potential-energy errors for tensorial SPLH and the
ordinary classical Boltzmann ensemble, both evaluated against the
Brillouin-zone-exact quantum reference at the same 13 anchor points using
the fixed convention $V_{\min}=0$; these percentages are therefore
convention dependent and are used only as a common plotting scale.
At $\beta=2.5$, the
local quadratic Gaussian remains formally defined, with
$\zeta_{\max}=0.9746<1$, yet the SPLH energy error has already reached
$+17.40\%$, while the classical baseline is $-38.50\%$.
(b) The registered finite-bin density discrepancy reaches
$D_{L^1}\simeq0.115$ before the first caustic at
$\beta_c=2.5651$; the corresponding fully resolved
continuum-density error is $0.11747$ at $\beta=2.5$.
(c) The exact primitive $P=64$ discretization error remains negligible
on this scale; at $\beta=2.5$, the SPLH energy error exceeds the
finite-$P$ bias by a factor of approximately $854$. The caustic marks loss of
local Gaussian existence rather than the onset of quantitative inaccuracy.
}
\label{fig:before-caustic}
\end{figure*}

The magnitude of the SPLH energy error is therefore approximately
$854$ times larger than the primitive finite-$P$ bias
[Fig.~\ref{fig:before-caustic}(c)].  The pre-caustic SPLH error is therefore distinct from the
imaginary-time discretization error of the $P=64$ reference.

Thus, even for a globally defined local Gaussian, the condition
\[
\zeta_{\max}<1
\]
does not bound the density error.

\section{Broken symmetry and an off-stationary first caustic}
\label{sec:offstationary}

We break the triangular benchmark's symmetry by assigning
inequivalent amplitudes and phases to the three Fourier
components:
\begin{equation}
V(\mathbf r)
=
V_0-
\sum_{j=1}^{3}
A_j
\cos
\left(
\mathbf G_j\cdot\mathbf r+\phi_j
\right),
\label{eq:asymmetric_potential}
\end{equation}
with
\begin{equation}
\begin{aligned}
(A_1,A_2,A_3) &= (1,0.78,0.62),\\
(\phi_1,\phi_2,\phi_3) &= (0,0.23,0.71).
\end{aligned}
\label{eq:asymmetric_parameters}
\end{equation}
As before, $M=\hbar=|\mathbf G_j|=1$, and $V_0=2.2876040615$ is fixed
by the convention $V_{\min}=0$.  This potential is used as a
synthetic asymmetric periodic benchmark rather than as a
material-specific model.  A translation cannot remove all three phases. The resulting
landscape breaks the inversion and rotational symmetries of the
triangular reference.
It contains inequivalent saddles and spatially rotating Hessian
eigenvectors [Fig.~\ref{fig:offstationary}(a)].

A survey of the potential's stationary points gives the following
candidate caustics.  At the maximum, the Hessian eigenvalues are
\begin{equation}
(\kappa_1,\kappa_2)
=
(-1.12373,-0.68538),
\end{equation}
which would imply
\begin{equation}
\beta_c^{\mathrm{max}}
=
2.96360.
\label{eq:beta_max_caustic}
\end{equation}
The two inequivalent saddles become singular only at
\begin{equation}
\beta_c^{s_2}=3.38315,
\qquad
\beta_c^{s_1}=3.48438.
\label{eq:saddle_caustics}
\end{equation}

The full Hessian field gives a different result.  Searching the
entire primitive cell, rather than only its stationary points, yields
the most negative curvature
\begin{equation}
\kappa_{\min}^{\mathrm{global}}
=
-1.342199,
\label{eq:global_kappa_min}
\end{equation}
at approximately
\begin{equation}
(s,t)
\simeq
(0.49944,0.46254),
\label{eq:global_caustic_location}
\end{equation}
where $(s,t)$ are reduced coordinates within the primitive cell.
At this point $\lVert\nabla V\rVert=0.50006$, so the curvature
minimum is unambiguously nonstationary.  A $2048^2$ field scan gives
$-1.34219848$, while continuous multistart minimization gives
$-1.3421987532$.  The first Gaussian caustic
occurs at
\begin{equation}
\beta_c^{\mathrm{global}}
=
2.711699,
\label{eq:global_beta_caustic}
\end{equation}
and the resulting ordering is
\begin{equation}
\beta_c^{\mathrm{global}}
<
\beta_c^{\mathrm{max}}
<
\beta_c^{s_2}
<
\beta_c^{s_1}.
\label{eq:offstationary-ordering}
\end{equation}

Figure~\ref{fig:offstationary}(b) shows the local stability field
immediately before the first instability.  At $\beta=2.70$,
\begin{equation}
\zeta_{\max}=0.99568<1,
\label{eq:asym_zeta_270}
\end{equation}
so the tensorial SPLH construction remains formally defined
everywhere in the primitive cell.  Nevertheless, the exact
Brillouin-zone potential energy is
\begin{equation}
\langle V\rangle_{\mathrm{ex}}
=
0.6568320610,
\end{equation}
whereas the SPLH result is
\begin{equation}
\langle V\rangle_{\mathrm{SPLH}}
=
0.73858444.
\end{equation}
The energy difference (independent of the energy zero) is
$\langle V\rangle_{\mathrm{SPLH}}-\langle V\rangle_{\mathrm{ex}}
=0.081752379$.  With the fixed convention $V_{\min}=0$, the relative
error is therefore
\begin{equation}
\Delta V_{\mathrm{SPLH}}
=
+12.45\%.
\label{eq:asym-energy-error}
\end{equation}

As above, the relative energy error depends on the fixed
energy-origin convention; Sec.~\ref{sec:pimc} supplies a
density comparison that does not depend on the energy origin.  The asymmetric landscape thus also exhibits pre-caustic
approximation error, with the first caustic located away from
stationary points.
Matching the Gaussian-existence parameter or local third- and
fourth-derivative Taylor diagnostics does not collapse the energy-error
curves of these two Fourier landscapes (Supplemental Sec.~S8).
The two examples do not establish a general result.

The off-stationary location also has a practical consequence.
Stationary-point analysis alone is insufficient to locate the
first caustic in this landscape.  The relevant quantity is the most negative Hessian
eigenvalue over the \emph{entire} configuration space.  In the
present example, restricting the analysis to stationary points would
overestimate the first-caustic inverse temperature by approximately
$9\%$.

Finally, the exact Brillouin-zone quantum reference remains smooth
through $\beta_c^{\mathrm{global}}$.  The singularity is therefore a
property of the local Gaussian approximation rather than a physical
singularity of the underlying quantum equilibrium problem.

\section{Physical occupation of Gaussian-invalid regions}
\label{sec:occupation}

Beyond $\beta_c^{\mathrm{global}}$, the unmodified SPLH construction
is undefined wherever $\zeta(\mathbf r)\geq1$.  The spatial extent of this region,
however, does not by itself determine its relevance to equilibrium
quantum statistics.

We therefore distinguish the geometric fraction of the primitive
cell that is locally Gaussian-invalid,
\begin{equation}
f_{\mathrm{inv}}
=
\frac{1}{\mathcal A}
\int_{\mathcal A}
d\mathbf r\,
\Theta
\left[
\zeta(\mathbf r)-1
\right],
\label{eq:invalid-area}
\end{equation}
from the exact quantum probability carried by the same region,
\begin{equation}
p_{\mathrm{inv}}
=
\int_{\mathcal A}
d\mathbf r\,
P_{\mathrm{ex}}(\mathbf r)
\Theta
\left[
\zeta(\mathbf r)-1
\right].
\label{eq:invalid-prob}
\end{equation}
Here $P_{\mathrm{ex}}$ is normalized according to
Eq.~\eqref{eq:exact_position_density}.

The difference between these two measures appears immediately beyond
the first caustic.  At $\beta=2.72$, the Gaussian-invalid region
occupies approximately
\begin{equation}
f_{\mathrm{inv}}
\simeq
1.89\times10^{-3}
\end{equation}
of the primitive-cell area, while its exact quantum probability is
only
\begin{equation}
p_{\mathrm{inv}}
\simeq
8.31\times10^{-6}.
\end{equation}

\begin{figure*}[tb]
\centering
\includegraphics[width=0.96\textwidth]{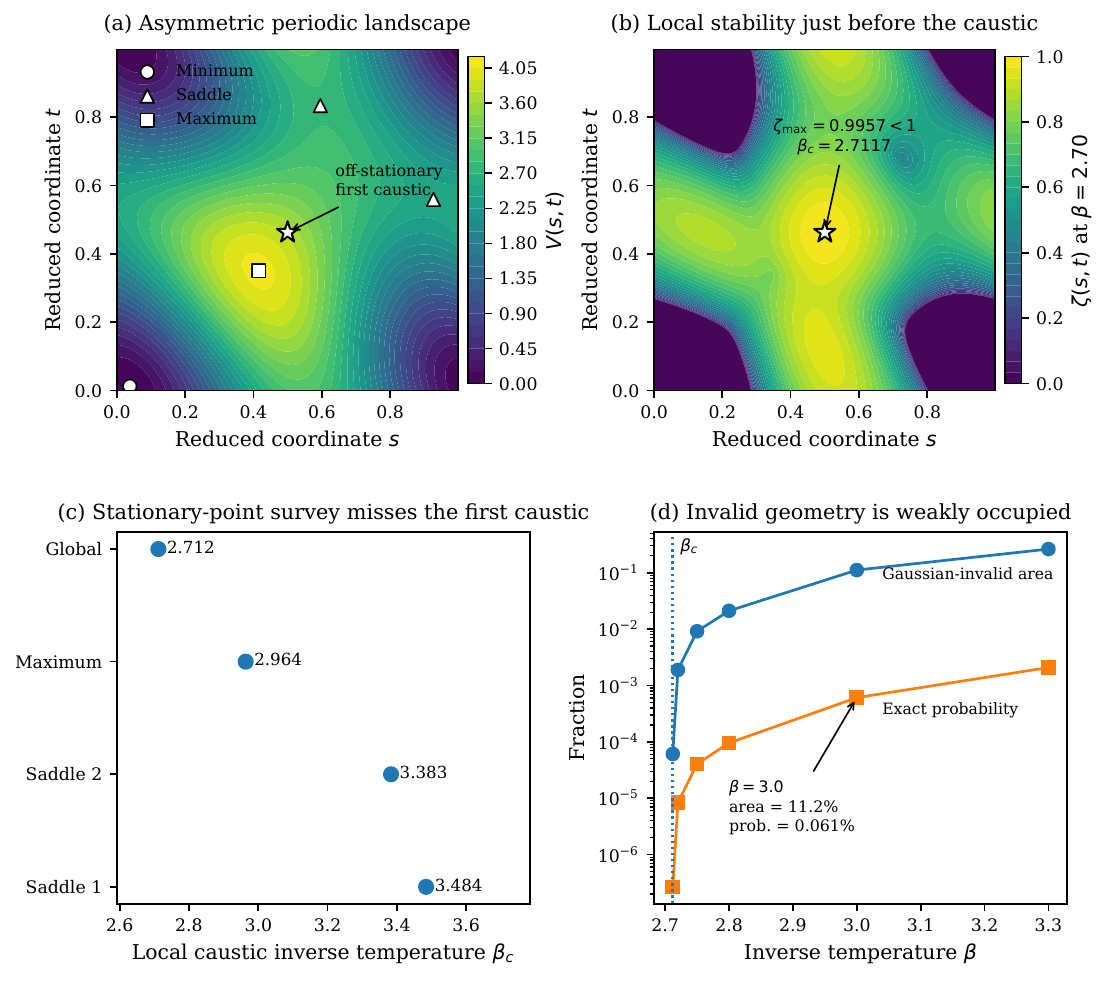}
\caption{%
Broken symmetry, an off-stationary first caustic, and the distinction
between geometric invalidity and physical occupation.
(a) Asymmetric periodic benchmark potential.  The stationary points
are indicated together with the location of the most negative
Hessian eigenvalue, which occurs at a generic nonstationary point.
(b) Local stability field $\zeta(\mathbf r)$ at $\beta=2.70$, just
below the global first caustic.  The maximum value is
$\zeta_{\max}=0.9957<1$.
(c) Inverse temperatures of the first Gaussian singularities.
The global caustic occurs at
$\beta_c^{\mathrm{global}}=2.7117$, before the maximum
($2.9636$) and both inequivalent saddles ($3.3831$ and $3.4844$).
(d) Fraction of Gaussian-invalid configuration space compared with
the exact quantum probability carried by the same region.
At $\beta=3.0$, $11.2\%$ of the cell is locally invalid but carries
only $0.061\%$ of the exact probability.
}
\label{fig:offstationary}
\end{figure*}

As $\beta$ increases, the invalid area grows much faster than
its quantum occupation.  At $\beta=3.0$,
\begin{equation}
f_{\mathrm{inv}}
=
0.1116,
\qquad
p_{\mathrm{inv}}
=
6.09\times10^{-4},
\label{eq:beta3-invalidity}
\end{equation}
so more than $11\%$ of the primitive cell is locally
Gaussian-invalid, while only about $0.061\%$ of the exact quantum
probability occupies that region
[Fig.~\ref{fig:offstationary}(d)].

Equivalently,
\begin{equation}
\frac{
p_{\mathrm{inv}}
}{
f_{\mathrm{inv}}
}
\simeq
5.45\times10^{-3},
\label{eq:invalid_probability_ratio}
\end{equation}
showing that the mean exact probability density inside the invalid
region is depleted by a factor of approximately $183$ relative to a uniform
distribution over the cell.

This disparity persists farther beyond the caustic.  At
$\beta=3.3$, approximately $26.3\%$ of the primitive-cell area is
Gaussian-invalid, but that region carries only about $0.208\%$ of
the exact quantum probability.

The caustic criterion locates invalid configurations, but
their equilibrium relevance is probability weighted:
\[
\text{invalid area}
\;\not\equiv\;
\text{occupied probability}.
\]
Neither quantity alone bounds the SPLH density error.

\section{Independent path-integral Monte Carlo verification}
\label{sec:pimc}

We independently test the asymmetric benchmark by path-integral
Monte Carlo at
\begin{equation}
\beta=2.70,
\qquad
\zeta_{\max}=0.9957<1 .
\label{eq:pimc_validation_point}
\end{equation}
At this inverse temperature, below
$\beta_c^{\mathrm{global}}=2.7117$, SPLH remains defined
throughout the cell.

The PI-QMC calculation uses the primitive discretization with
$P=64$. A deterministic calculation of the corresponding finite-$P$
ensemble provides an exact discretized target for the sampling test.

\subsection{Finite-\texorpdfstring{$P$}{P} error is negligible on the SPLH
scale}
\label{sec:pimc_trotter}

The exact continuum potential energy at this point is
\begin{equation}
\langle V\rangle_{\mathrm{ex}}
=
0.6568320610 ,
\end{equation}
while the exact primitive $P=64$ result is
\begin{equation}
\langle V\rangle_{P=64}
=
0.6567185986 .
\label{eq:asym_P64_energy}
\end{equation}
The relative primitive discretization bias is therefore
\begin{equation}
\frac{
\langle V\rangle_{P=64}
-
\langle V\rangle_{\mathrm{ex}}
}{
\langle V\rangle_{\mathrm{ex}}
}
=
-0.01727\%.
\label{eq:asym-trotter-energy}
\end{equation}

The finite-$P$ bias is over two orders of magnitude
below the $+12.45\%$ SPLH error
[Eq.~\eqref{eq:asym-energy-error}].

The same conclusion holds at the distribution level.  On the
registered $16\times16$ primitive-cell partition used for the final
comparison, the deterministic finite-$P$ density differs from the
continuum quantum density by only
\begin{equation}
D_{L^1}
\left(
P_{64}^{\mathrm{ex}},
P_{\infty}^{\mathrm{ex}}
\right)
=
1.64\times10^{-4}.
\label{eq:density-trotter}
\end{equation}

\subsection{PI-QMC reproduces the finite-\texorpdfstring{$P$}{P} ensemble within
the sampling scale}
\label{sec:pimc_sampling}

An independent 16-chain potential-energy control gives
$\langle V\rangle_{\mathrm{PI\mbox{-}QMC}}
=0.65849\pm0.00348$ (between-chain SEM), consistent
with the exact finite-$P$ target $0.65671860$:
the chain-level Student-$t$ 95\% interval is
$[0.65106,0.66591]$.  Burn-in sensitivity and comparisons of the two retained halves
show no statistically resolved drift. An earlier, shorter exploratory
ensemble deviated from the finite-$P$ target by $+2.18$ between-chain
SEM; the independent longer ensemble does not reproduce that
displacement
(Supplemental Sec.~S1).
In contrast, the SPLH energy
$0.73858444$ differs from that exact target by $23.5$
times the energy SEM.  The random seeds, burn-in comparisons, and stationarity statistics
are reported in
Supplemental Sec.~S1~\cite{SupplementalMaterial}.

\begin{figure*}[tb]
\centering
\includegraphics[width=0.96\textwidth]{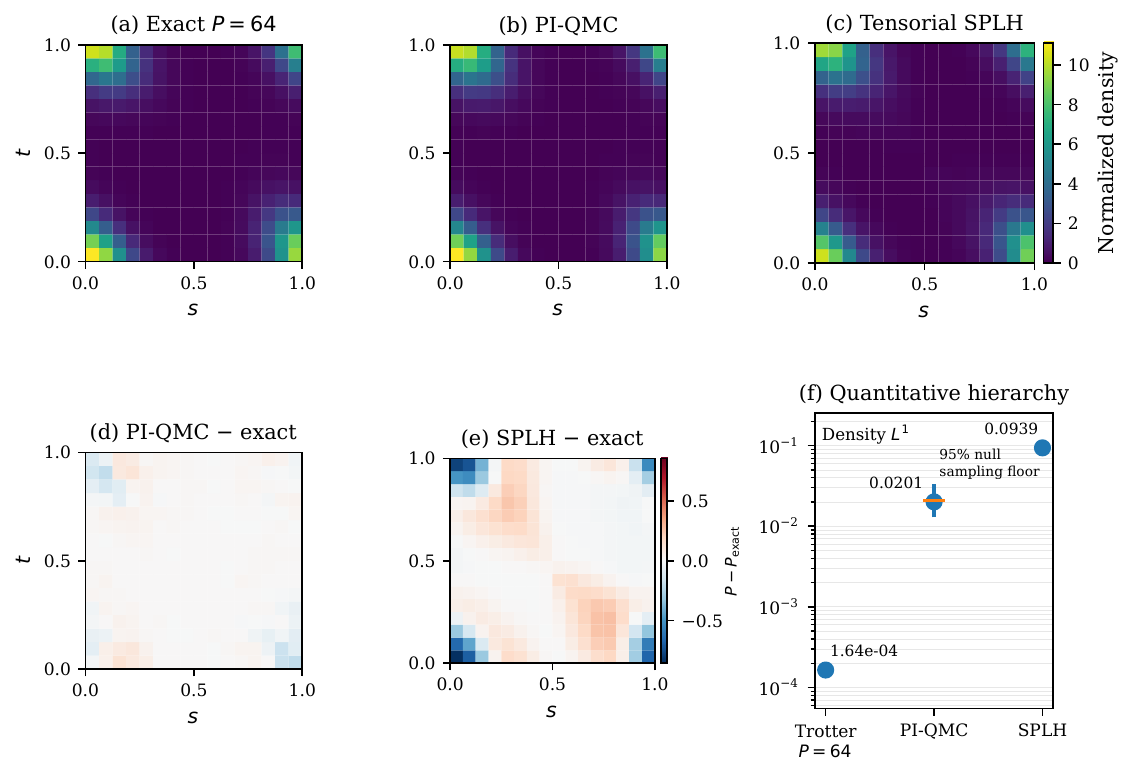}
\caption{%
Independent exact/PI-QMC validation of the pre-caustic SPLH breakdown
at $\beta=2.70$, where $\zeta_{\max}=0.9957<1$.
(a)--(c) Registered $16\times16$ physical-position densities for the
exact primitive $P=64$ ensemble, the archived 16-chain PI-QMC density
ensemble, and tensorial SPLH, shown on a common density scale.
(d),(e) Residual densities relative to the exact finite-$P$ reference.
On the common residual scale, the PI-QMC residual is small,
whereas the SPLH residual is larger and spatially structured.
(f) Quantitative hierarchy at the primary $16\times16$ resolution.  The
exact finite-$P$ distortion is $1.64\times10^{-4}$; the observed PI-QMC
distance is $0.0201$, with a variance-corrected centered whole-chain
null sampling-floor median $0.0210$ and central $95\%$ range
$0.0129$--$0.0337$; and the SPLH distance is $0.0939$. The plotted
arrays and all reported distances were independently reconstructed from archived
source data and the frozen density-noise-floor analysis outputs.
}
\label{fig:pimc-validation}
\end{figure*}

For the density comparison, we use the archived 16-chain ensemble.
All three densities in Fig.~\ref{fig:pimc-validation} are represented
on the same analytically registered $16\times16$ partition, without
interpolation, translation, or post hoc alignment.  The
PI-QMC density gives
\begin{equation}
D_{L^1}
\left(
P_{\mathrm{PI\mbox{-}QMC}},
P_{64}^{\mathrm{ex}}
\right)
=
0.02006 ,
\label{eq:density-pimc}
\end{equation}
whereas the tensorial SPLH density gives
\begin{equation}
D_{L^1}
\left(
P_{\mathrm{SPLH}},
P_{64}^{\mathrm{ex}}
\right)
=
0.09391 .
\label{eq:density-SPLH}
\end{equation}

\subsection{Chain-level sampling floor resolves the density comparison}
\label{sec:pimc_bootstrap}

A finite histogram has a nonzero expected $L^1$ distance
from its exact density even when the sampler is unbiased.
We therefore use a centered residual bootstrap on the
\emph{16 independent chain histogram vectors} to
determine the null sampling floor, with the standard
finite-sample variance correction $\sqrt{16/15}$.
Neither the beads nor the histogram bins are treated as
independent statistical replicates.  The bootstrap
implementation and its $8\times8$, $16\times16$ and
$32\times32$ resolution controls are documented in the
Supplemental Material~\cite{SupplementalMaterial}.

On the primary registered $16\times16$ partition,
PI-QMC gives $D_{L^1}=0.02006$ from the exact
finite-$P$ density.  The bootstrap null median is
$0.02103$, the central 95\% null interval is
$[0.01291,0.03371]$, and the upper-tail
probability is $0.576$.  The other two tested histogram resolutions lead to the same
conclusion.
By contrast, the pre-mapping SPLH distance is
$0.09391$, substantially above the sampling floor.

The observed error hierarchy is
\[
D_{L^1}^{\mathrm{Trotter}}
\ll D_{L^1}^{\mathrm{PI\mbox{-}QMC}}
\simeq D_{L^1}^{\mathrm{null,med}}
\ll D_{L^1}^{\mathrm{SPLH}},
\]
with values $1.64\times10^{-4}$, $0.02006$,
$0.02103$ and $0.09391$, respectively.
Thus the PI-QMC histogram is statistically compatible
with its finite-$P$ quantum target while the SPLH
distribution is not, despite $\zeta_{\max}=0.9957<1$.

\section{Interacting four-coordinate accuracy benchmarks}
\label{sec:exact4d_mapping}

\subsection{Separable interacting limit: final mapping}
\label{sec:separable_mapping}

The two-dimensional periodic benchmarks establish pre-caustic
errors in the renormalized pre-mapping density.
We test the final harmonic mapping of
Ref.~\cite{Sadhasivam2026} against an independent continuum
quantum reference for an interacting four-coordinate Hamiltonian.
Exact separation into one-dimensional relative modes permits direct
application of the mapping prescription reconstructed from the
deposited data.

For two particles with in-plane coordinates
$\mathbf r_e=(x_e,y_e)$ and $\mathbf r_h=(x_h,y_h)$,
we take
\begin{equation}
\begin{aligned}
\hat H_{\mathrm{sep}}
=\sum_{\alpha=x,y}\bigg[
&\frac{\hat p_{e,\alpha}^2}{2m_e}
+\frac{\hat p_{h,\alpha}^2}{2m_h}
+\frac{\omega^2}{2}
 (m_e r_{e,\alpha}^2+m_h r_{h,\alpha}^2)\\
&-\frac{g}{\sqrt{(r_{e,\alpha}-r_{h,\alpha})^2+D^2}}
\bigg].
\end{aligned}
\label{eq:separable4d_hamiltonian}
\end{equation}
We use $m_e=0.58m_0$, $m_h=0.36m_0$,
$\hbar\omega=6$ meV,
$g=0.08\,\mathrm{eV\,nm}$, and $D=4$ nm.
The interaction couples each electron coordinate to the corresponding
hole coordinate; the model therefore contains nontrivial
electron--hole correlations in the original four coordinates.

The exact transformation
$\mathbf R=(m_e\mathbf r_e+m_h\mathbf r_h)/(m_e+m_h)$,
$\boldsymbol\rho=\mathbf r_e-\mathbf r_h$
separates $\hat H_{\mathrm{sep}}$ into two harmonic
center-of-mass modes and two identical but anharmonic relative modes,
\begin{equation}
\hat H_{\rho_\alpha}
=-\frac{\hbar^2}{2\mu}\frac{d^2}{d\rho_\alpha^2}
+\frac{\mu\omega^2\rho_\alpha^2}{2}
-\frac{g}{\sqrt{\rho_\alpha^2+D^2}},
\quad
\mu=\frac{m_em_h}{m_e+m_h}.
\label{eq:separable4d_relative}
\end{equation}
The relative quantum equilibrium density is obtained by independent
spectral diagonalizations: a finite-difference continuum Hamiltonian
and a 224-state harmonic-oscillator basis with Gauss--Hermite
matrix elements.  At $40$ K their normalized relative densities
agree to $1.33\times10^{-6}$ in $L^1$, well below the differences
examined below.  Both harmonic center-of-mass factors are exact.
By the coordinate covariance of
Eq.~\eqref{eq:linear_coordinate_invariance} and the
block-diagonal mass-weighted Hessian in these coordinates,
Eq.~\eqref{eq:tensorial_SPLH_density} in the original
particle coordinates equals the product of the two scalar
relative pre-mapping densities and the exact harmonic
center-of-mass factors.  Thus the pre-mapping column in
Table~\ref{tab:separable4d_accuracy} tests the tensorial
construction in its interacting separable limit.
The full four-coordinate $L^1$ error involves a product of two
relative-coordinate densities and is distinct from the two-coordinate
periodic $L^1$ error of Sec.~IV.

We recovered the one-dimensional \emph{numerical} final-mapping
prescription of Ref.~\cite{Sadhasivam2026} directly from six
original double-well probability curves in the Cambridge
data record of Ref.~\cite{SadhasivamData2026}.
The reconstruction requires replacing negative local curvatures by
zero and taking the potential minimum as the energy origin.
For each exactly separable relative coordinate, the resulting
prescription is
\begin{equation}
p_{\rm map}(\rho)\propto
\sqrt{\Xi_{\mathrm{clip}}(\rho)}
\exp\left[
-\beta\bigl(V_\rho(\rho)-V_{\rho,\min}\bigr)
\Xi_{\mathrm{clip}}(\rho)\right],
\label{eq:author_final_mapping}
\end{equation}
where $\Xi_{\mathrm{clip}}=\tanh a/a$,
$a=\tfrac12\beta\hbar
\sqrt{\max[0,V_\rho''(\rho)]/\mu}$
and $\Xi_{\mathrm{clip}}=1$ when $a=0$.
The six deposited curves are reproduced with a maximum absolute
pointwise discrepancy of $1.5\times10^{-12}$.
Clipping yields a finite final mapping, distinct from the
tangent continuation and its unmodified Gaussian caustic.
Global separation makes this modewise prescription well defined.
A corresponding modewise final mapping for coupled potentials would
require a nonlocal partition of the potential increment among modes.
Different partitions can agree in the scalar, separable, and harmonic
limits yet yield inequivalent coupled mappings.

\begin{figure*}[tb]
\centering
\includegraphics[width=0.96\textwidth]{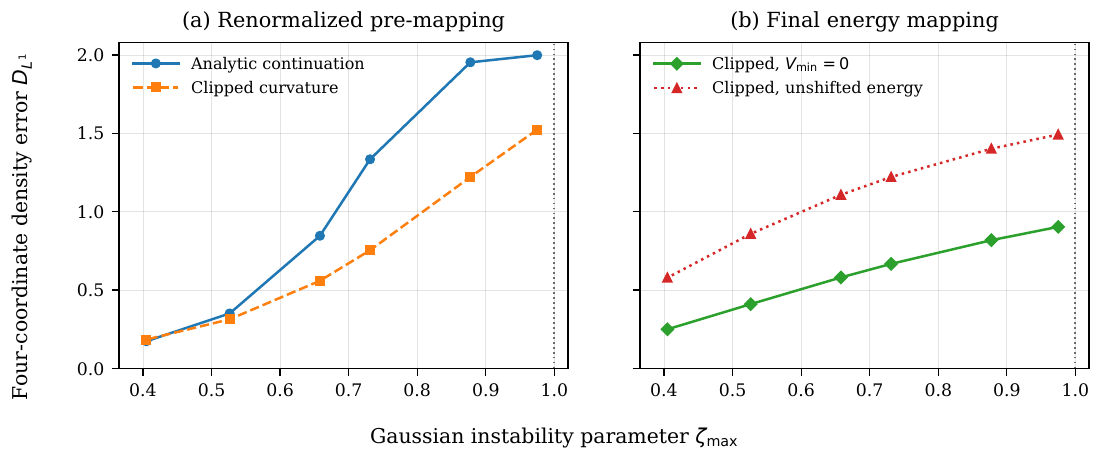}
\caption{\label{fig:separable4d_mapping}
Full four-coordinate density error of the exactly separable
interacting model against a continuum spectral quantum reference.
(a) Unmodified pre-mapping and curvature-clipped pre-mapping.
(b) Clipped final mapping with the minimum-zero convention
($V_{\min}=0$) and with the unshifted potential. Both panels use
identical scales and the same six quantum reference densities.
Supplemental Table~S13 lists the four sets of errors.
The horizontal parameter is evaluated from the original,
unclipped Hessian.}
\end{figure*}

Because the exact center-of-mass factors agree, the $L^1$ error
of the full normalized four-coordinate distribution is
\begin{equation}
D_{L^1}^{(4)}
=\int d\rho_x\,d\rho_y\,
\left|
p_{\rm ex}(\rho_x)p_{\rm ex}(\rho_y)
-p_{\rm app}(\rho_x)p_{\rm app}(\rho_y)
\right|.
\label{eq:separable_full4d_l1}
\end{equation}
Table~\ref{tab:separable4d_accuracy} compares the unmodified pre-mapping density with its
curvature-clipped counterpart and the final mapping reconstructed
from the source data.
The parameter $\zeta_{\max}$ is always evaluated from the
\emph{unclipped} Hessian, so it tests existence of the local
quadratic Gaussian rather than the regularized rule.
Figure~\ref{fig:separable4d_mapping} additionally plots the
unshifted-energy final mapping, which is not among the three
approximations compared in Table~\ref{tab:separable4d_accuracy};
its six numerical values appear in Supplemental
Table~S13~\cite{SupplementalMaterial}.
\begin{table}[tb]
\caption{\label{tab:separable4d_accuracy}
Exact full-four-coordinate density errors $D_{L^1}^{(4)}$
in the interacting separable Hamiltonian
of Eq.~\eqref{eq:separable4d_hamiltonian}.
The pre-map clipping control isolates the effect of curvature
clipping from the final-mapping substitution.}
\begin{ruledtabular}
\begin{tabular}{ccccc}
$T$ (K) & $\zeta_{\max}$ & Pre-map & Clip control & Final map\\
\hline
27 & 0.9749 & 1.9985 & 1.5237 & 0.9031\\
30 & 0.8774 & 1.9530 & 1.2213 & 0.8182\\
36 & 0.7312 & 1.3344 & 0.7540 & 0.6670\\
40 & 0.6581 & 0.8461 & 0.5591 & 0.5806\\
50 & 0.5265 & 0.3509 & 0.3135 & 0.4102\\
65 & 0.4050 & 0.1735 & 0.1842 & 0.2496
\end{tabular}
\end{ruledtabular}
\end{table}

Near the first caustic, final mapping substantially reduces the
error of the original pre-map, although the remaining discrepancy
is large.
At $27$ K, the analytic-continuation pre-map value
$D_{L^1}^{(4)}=1.9985$ approaches the largest possible
distance $2$ between normalized probability densities.
This occurs close to the first pole of
$\Xi=\tan\eta/\eta$: the near-caustic pre-map weight becomes
strongly concentrated and nearly disjoint from the exact
quantum density.  The clipped final mapping is a different
prescription and does not inherit this tangent pole.
At $50$ K, where $\zeta_{\max}=0.5265<1$,
the mapped error is $0.4102$, larger than the pre-map errors
$0.3509$ and $0.3135$.  At $40$ K curvature clipping alone
reduces the error from $0.8461$ to $0.5591$, while the final
substitution gives $0.5806$.  Thus the effects of clipping and
mapping cannot be conflated, and the local Gaussian existence
condition does not supply an accuracy bound even for the mapped
multidimensional density.

\subsection{Pre-mapping accuracy with coupled relative and center-of-mass motion}
\label{sec:coupled_soft_accuracy}

To test the tensorial pre-mapping density beyond the separable
limit, we retain the masses, $g$ and $D$ of
Eq.~\eqref{eq:separable4d_hamiltonian}, but take a central
soft-Coulomb interaction:
\begin{equation}
\hat H_{\rm c}=\sum_{a=e,h}
\left[\frac{\hat{\mathbf p}_a^2}{2m_a}
+\frac{m_a\omega_a^2}{2}|\mathbf r_a|^2\right]
-\frac{g}{\sqrt{|\mathbf r_e-\mathbf r_h|^2+D^2}}.
\label{eq:central_coupled_soft}
\end{equation}
For equal frequencies ($\hbar\omega_e=\hbar\omega_h=6$
meV), the harmonic COM separates but the relative
Cartesian directions do not.  Comparison with independent radial finite-volume and
oscillator-basis quantum calculations gives pre-mapping
full joint-density errors
$D_{L^1}^{(4)}=1.9333$ at $27$ K
($\zeta_{\max}=0.974931$) and $0.7293$ at $40$ K
($\zeta_{\max}=0.65808$).
The full density discrepancy equals the radial-marginal
discrepancy here because the normalized COM factor is
identical and the relative densities are isotropic.
At both temperatures, independent two-ring PI-QMC
radial histograms at $P=64,128,256$ (eight chains per
resolution) agree with the spectral density at the
whole-chain sampling scale, whereas SPLH has large
errors even on the same bins (Supplemental Sec.~S15).

For unequal confinement, $\hbar\omega_e=8$ meV and
$\hbar\omega_h=5$ meV, the transformed potential contains
\begin{equation}
V_{\rm mix}=\mu(\omega_e^2-\omega_h^2)
\mathbf R\cdot\boldsymbol\rho .
\label{eq:com_relative_soft_coupling}
\end{equation}
Neither COM--relative nor relative Cartesian factorization
is then available.  At $40$ K, the global maximum
$\zeta_{\max}=0.655976$ follows from the minimum
radial interaction curvature (Supplemental Sec.~S15).
We diagonalize the full coupled Hamiltonian in total
angular-momentum sectors, and independently in a
Cartesian oscillator basis.  The full normalized joint
density error is $D_{L^1}^{(4)}=0.76290$ for the
unmodified, analytically continued pre-mapping.
Integrating out the overall rotation retains the two radii and
the relative angle. An independent Hessian-clipped
\emph{pre-mapping} control, using clipped eigenvalues in
both $\Xi_\beta$ and $\Phi_\beta$ on the same exact
quantum reference, gives $D_{L^1}^{(4)}=0.54714$.
For the mixed moment
$\langle\mathbf R\cdot\boldsymbol\rho\rangle$, the
quantum value is $-6.044~{\rm nm}^2$, the original
pre-map gives $+1.099~{\rm nm}^2$, and clipping gives
$-0.876~{\rm nm}^2$. Clipping corrects the sign at this temperature, but substantial
errors in the full density and the magnitude of the correlation
remain before the caustic.
Convergence and direct original-coordinate $4\times4$
Hessian checks are reported in Supplemental Sec.~S15
and Table~S16~\cite{SupplementalMaterial}.
A scan at 27, 30, 36, 40, 50, and 65 K, using the corresponding
full quantum densities as references, shows clipped errors decreasing from about $1.23$
near the caustic to $0.185$ at 65 K.
The clipped mixed correlation retains the wrong sign
at 27, 30 and 36 K (Supplemental Table~S17).
The source-derived scalar final mapping is tested in the
separable benchmark of Sec.~\ref{sec:separable_mapping}.

\section{Interacting unequal-mass pair in the Gaussian-invalid regime}
\label{sec:interacting_pair}

We next examine Gaussian-invalid occupation in two unequal-mass,
four-coordinate electron--hole models with bilayer-Keldysh
interaction: a periodic moir\'e-plus-wall model and a confined
harmonic model.  Moir\'e-modulated interlayer excitons
provide a natural physical setting for such coupled-coordinate models
\cite{Yu2017,WuLovornMacDonald2018,Regan2022}; long-lived interlayer
excitons and moir\'e-trapped emission have been reported in several
heterobilayer systems
\cite{Rivera2015,Seyler2019,Tran2019,Jin2019,Wilson2021}.  PI-QMC has also been
used previously to resolve
few-body excitonic correlations and binding in two-dimensional
semiconductors and TMD monolayers
\cite{VelizhaninSaxena2015,KylanpaaKomsa2015}.  In both models, the spectrum of the full mass-weighted Hessian
determines the invalid region.

\subsection{Four-dimensional mass-weighted stability problem}
\label{sec:pair_model}

For in-plane electron and hole coordinates $\mathbf r_e$ and
$\mathbf r_h$, the Hamiltonian is
\begin{equation}
\begin{aligned}
\hat H_{eh}
={}&
\frac{\hat{\mathbf p}_e^2}{2m_e}
+
\frac{\hat{\mathbf p}_h^2}{2m_h}
+
V_e(\mathbf r_e)
+
V_h(\mathbf r_h)
\\
&+
U(\rho),
\qquad
\rho=|\mathbf r_e-\mathbf r_h|,
\end{aligned}
\label{eq:pair_hamiltonian}
\end{equation}
with the four-dimensional mass matrix
\begin{equation}
\mathsf M_{eh}
=
\mathrm{diag}(m_e,m_e,m_h,m_h).
\label{eq:pair_mass_matrix}
\end{equation}
The particle masses are $m_e=0.58m_0$ and $m_h=0.36m_0$, giving the
reduced mass $\mu=0.22213m_0$ \cite{Kormanyos2015}.  The attractive
interaction is the analytic finite-separation bilayer-Keldysh
(BLK) approximation of Kamban and Pedersen, built on the Rytova--Keldysh
screened interaction for two-dimensional semiconductors
\cite{Rytova1967,Keldysh1979,CudazzoTokatlyRubio2011,Berkelbach2013,%
Chernikov2014,KambanPedersen2020},
\begin{equation}
V_{\rm BLK}(\rho)
=
-\frac{\pi C}{2(r_0^{(e)}+r_0^{(h)})}
\left[
H_0(x)-Y_0(x)
\right],
\label{eq:blk_potential}
\end{equation}
where
$C=e^2/(4\pi\epsilon_0)$, $H_0$ and $Y_0$ are the Struve and Bessel
functions of order zero, and
\begin{equation}
x
=
\frac{\kappa\sqrt{\rho^2+D^2}}
{r_0^{(e)}+r_0^{(h)}}.
\label{eq:blk_argument}
\end{equation}
We use $D=0.60$ nm,
$r_0^{(e)}=4.479911$ nm,
$r_0^{(h)}=3.493451$ nm, and $\kappa=4.945$.
The finite layer separation regularizes the interaction at
$\rho=0$.  The production PI-QMC Hamiltonian also contains the same
distant radial wall used in the validated two-body sampler,
\begin{equation}
V_{\rm wall}(\rho)
=
0.08\,\mathrm{eV}
\left(
\frac{\rho}{15\,\mathrm{nm}}
\right)^8,
\label{eq:pair_wall}
\end{equation}
so that $U=V_{\rm BLK}+V_{\rm wall}$.  The wall defines the finite
interacting benchmark rather than representing a microscopic force: the
periodic one-body landscapes do not confine the electron--hole separation
and $V_{\rm BLK}(\rho)\to0$ at large $\rho$, so an unbounded planar
relative coordinate would carry an infinite dissociated configurational
area in the canonical integral.  Both carriers see the
identical zero-phase first-shell landscape
\begin{equation}
V_e(\mathbf r)=V_h(\mathbf r)
=A\sum_{j=1}^{3}\cos(\mathbf G_j\!\cdot\!\mathbf r),
\qquad A=45\ {\rm meV},
\label{eq:pair_moire_potentials}
\end{equation}
where $A$ is the amplitude of each cosine harmonic,
$\mathbf G_1=G(1,0)$,
$\mathbf G_{2,3}=G(-1/2,\pm\sqrt3/2)$,
$G=4\pi/(\sqrt3L)$, and $L=20$ nm.  Both registry origins are
$(0,0)$; there is no relative phase, spatial offset, energy offset, or
electric field in the calculation reported below.  For a compact pair, the in-phase choice suppresses leading-order
relative-coordinate forcing and helps explain the small moir\'e
contribution to the unstable radial-relative mode. The Hessian
analysis in the Supplemental Material~\cite{SupplementalMaterial}
uses this Hamiltonian; no comparative phase-offset scan is performed.
The parameters define a physically scaled benchmark of equilibrium
position statistics, not a material-specific prediction or a study
of real-time dynamics.

Let $H_e$, $H_h$, and $H_U$ denote the two-dimensional Hessians of
$V_e$, $V_h$, and $U(\mathbf r_e-\mathbf r_h)$, respectively.  The
full configuration-space Hessian is
\begin{equation}
H_{4D}
=
\begin{pmatrix}
H_e+H_U & -H_U\\
-H_U & H_h+H_U
\end{pmatrix},
\label{eq:pair_hessian}
\end{equation}
and the local stability problem is governed by
\begin{equation}
W_{4D}
=
\mathsf M_{eh}^{-1/2}
H_{4D}
\mathsf M_{eh}^{-1/2}.
\label{eq:pair_mass_weighted_hessian}
\end{equation}
The unequal-mass spectrum cannot be obtained by a single
scalar Hessian rescaling.  For an isolated central interaction,
\begin{equation}
\mathrm{spec}(W_{\rm int})
=
\left\{
0,0,
\frac{U''(\rho)}{\mu},
\frac{U'(\rho)}{\mu\rho}
\right\},
\label{eq:isolated_pair_spectrum}
\end{equation}
whereas the periodic one-body potentials mix center-of-mass and
relative motion. For an isolated central pair, the radial-relative
mode (which changes $\rho$) gives the instability criterion
\begin{equation}
U''(\rho)
<
-\mu\left(\frac{\pi k_{\mathrm B} T}{\hbar}\right)^2
\quad\Longrightarrow\quad
\zeta_\rho>1.
\label{eq:central_pair_radial_criterion}
\end{equation}
For the coupled benchmarks, $\zeta$ is evaluated from the
full four-dimensional matrix in
Eq.~\eqref{eq:pair_mass_weighted_hessian}.

The isolated BLK radial-relative mode nevertheless provides a useful
analytic scale for interpreting the result.  Because the finite layer
separation regularizes the interaction, the contact curvature is
$V_{\rm BLK}''(0)\simeq+0.378~\mathrm{eV\,nm^{-2}}$ rather than a
negative Coulomb divergence.  The radial curvature changes sign at
$\rho_0\simeq0.5281$ nm, leaving a finite locally stable core.  At
$T=20$ K the BLK-only radial mode crosses $\zeta=1$ at
\begin{equation}
\rho_{\rm in}\simeq0.5283~\mathrm{nm},
\qquad
\rho_{\rm out}\simeq18.7~\mathrm{nm}.
\label{eq:blk_invalid_annulus}
\end{equation}
The inner crossing lies only about $2\times10^{-4}$ nm beyond the
curvature sign change, so at this temperature the onset of negative BLK
radial curvature and the onset of Gaussian invalidity are practically
coincident.  The production $P=256$ ensemble has median and mean
separations of $1.64$ and $1.83$ nm, respectively, while the largest
separation in the independent long-chain edge diagnostic is only
$11.50$ nm.  The outer crossing lies beyond both the $15$ nm wall scale and
all separations sampled in this diagnostic.  The isolated interaction therefore predicts
that the sampled compact-pair regime is controlled primarily by the small
finite-$D$ stable core rather than by the remote outer edge.  This observation suggests a large invalid occupation. The full
four-coordinate PI-QMC analysis below determines its finite-$P$
value, including the moir\'e potentials, unequal masses, wall, and
mode mixing.

\subsection{PI-QMC occupation estimator}
\label{sec:pair_estimator}

For each stored ring-polymer configuration $s$ and imaginary-time
slice $j$, electron and hole positions are evaluated at the same
slice.  Their Gaussian-invalid occupation is
\begin{equation}
\widehat p_{\rm inv}^{(P)}
=\frac{1}{N_{\rm cfg}P}
\sum_{s=1}^{N_{\rm cfg}}\sum_{j=0}^{P-1}
\Theta[\zeta(\mathbf r_{e,j}^{(s)},\mathbf r_{h,j}^{(s)})-1].
\label{eq:pair_pinv_estimator}
\end{equation}
Uncertainties are obtained from independent chain means, not
from treating correlated beads as independent observations.
The original moir\'e-plus-wall calculation uses ten independent
chains each at $P=64,128,256$; each chain has 60000 Monte Carlo
steps, a 15000-step discarded prefix, and 2250 saved configurations.
The two-body sampler combines Brownian-bridge staging with
lattice-scale global moves~\cite{PollockCeperley1984,
SprikKleinChandler1985}; the independently validated
implementation is archived with this study's numerical data
\cite{JarzynkaData2026}.

\subsection{Occupation of the Gaussian-invalid region}
\label{sec:pair_result}

The original periodic-moir\'e/BLK Hamiltonian places most of its
finite-$P$ equilibrium bead marginal in the Gaussian-invalid
region.  At $P=256$,
\begin{equation}
\begin{aligned}
\widehat p_{\rm inv}^{(256)}&=0.92485,\\
p_{\rm inv}^{(256)}&\in[0.92404,0.92546]
\quad(95\%\ {\rm CI}).
\end{aligned}
\label{eq:pair_pinv_256}
\end{equation}
The finite-$P$ ladder in Table~\ref{tab:pair_pinv}
increases from 0.88960 at $P=64$ to 0.92485 at
$P=256$.  The change from $P=128$ to $P=256$, evaluated from the unrounded
means, is 0.00879.
At $P=256$ the mean chain-median instability parameter
is $\zeta_{50}=17.32$, and 90.877\% of the bead marginal
lies at $\zeta>5$.  The observed invalid occupation is
therefore not confined to a narrow layer around $\zeta=1$.

\begin{table}[tb]
\caption{\label{tab:pair_pinv}
Gaussian-invalid finite-$P$ bead-marginal occupation
for the original periodic-moir\'e-plus-wall electron--hole
Hamiltonian at $T=20$ K.  Intervals are the rounded 95\% chain-level
bootstrap intervals from ten independent runs;
their unrounded values appear in Supplemental
Table~S5~\cite{SupplementalMaterial}. The last
column gives the deep-invalid occupation.  These values are
not continuum estimates of the distinct harmonically
confined model in Sec.~\ref{sec:pair_blk_continuum}.}
\begin{ruledtabular}
\begin{tabular}{cccc}
$P$ & $\widehat p_{\rm inv}^{(P)}$ &
95\% CI & $f_{\zeta>5}$\\
\colrule
64  & 0.88960 & [0.88894,0.89021] & 0.87028\\
128 & 0.91607 & [0.91569,0.91644] & 0.89919\\
256 & 0.92485 & [0.92404,0.92546] & 0.90877\\
\end{tabular}
\end{ruledtabular}
\end{table}

The pair remains compact (mean separation $1.83$ nm).
Doubling the auxiliary wall length gives
$p_{\rm inv}^{(256)}=0.92549\pm0.00042$
(four-chain SEM); removing wall curvature only from the
\emph{classification Hessian} changes the occupation by
$1.22\times10^{-6}$.  Longer chains remain compatible.
The negative radial curvature of the BLK interaction
dominates the instability in the original periodic pair.
The most unstable eigenvector of the full mass-weighted Hessian
lies almost entirely along the electron--hole separation: its median
squared overlap with that direction is $O_\rho=0.9993$ for $\zeta>5$
(Supplemental Tables~S3--S4).
Controls that reclassify the same configurations with a modified
Hessian (Hessian-only), together with stationarity, burn-in,
interaction-table and wall controls, are detailed in
Tables~S5--S10~\cite{SupplementalMaterial}.

\subsection{Independent continuum benchmark for a confined BLK pair}
\label{sec:pair_blk_continuum}

A second BLK model provides an independent continuum quantum
reference.  We retain the masses, BLK interaction~\eqref{eq:blk_potential},
layer separation, and temperature of the preceding calculation, but replace its periodic
one-body potentials and distant radial wall by isotropic harmonic
confinement with $\hbar\omega=6$ meV.  The resulting interacting Hamiltonian is
\begin{equation}
\hat H_{\rm BLK}^{\rm harm}
=\sum_{a=e,h}\left[
\frac{\hat{\mathbf p}_a^2}{2m_a}
+\frac12m_a\omega^2|\mathbf r_a|^2
\right]+V_{\rm BLK}(|\mathbf r_e-\mathbf r_h|).
\label{eq:blk_harmonic_reference}
\end{equation}
The center of mass separates exactly. The remaining two-dimensional
relative Hamiltonian is diagonalized in angular-momentum sectors using a radial representation.  Halving the radial
finite-volume spacing from $0.01$ to $0.005$ nm changes the
quantum probability in the Gaussian-invalid annulus by
$2.7\times10^{-6}$.  The interval
$0.52852\lesssim\rho\lesssim14.18232$ nm, identified from
the mass-weighted Hessian of this Hamiltonian, carries
\begin{equation}
p_{\mathrm{inv,BLK}}^{\mathrm{QM}}
=0.928645.
\label{eq:blk_harm_pinv_exact}
\end{equation}

A separate two-ring PI-QMC test samples the same harmonic BLK
Hamiltonian with eight independent chains at each of seven
imaginary-time resolutions, $P=64$ to $4096$.
The measured invalid occupation increases from $0.88904$
at $P=64$ to $0.92550$ at $P=256$, and reaches
$0.92868$ at $P=2048$ and $0.92851$ at $P=4096$.
At the two highest resolutions the $95\%$ confidence intervals
from independent chains contain the spectral quantum result.
The measured radial position-density discrepancies decrease
to $D_{L^1}=0.00193$ and $0.00172$, respectively,
consistent with the whole-chain sampling-noise distribution.
The chain statistics and the complete seven-point resolution
ladder are given in the Supplemental Material
\cite{SupplementalMaterial}.

\begin{figure*}[tb]
\centering
\includegraphics[width=0.96\textwidth]{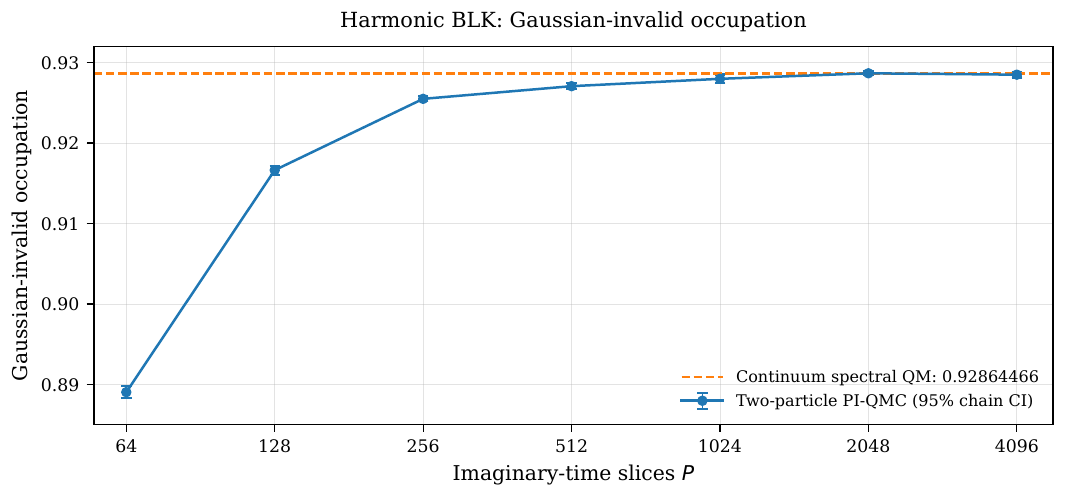}
\caption{\label{fig:blk_p_ladder}
Imaginary-time resolution test for the four-coordinate
harmonically confined BLK electron--hole pair at $20$ K.
At each resolution, the point is the mean Gaussian-invalid
occupation from eight independent two-particle PI-QMC chains;
error bars are the $95\%$ Student-$t$ confidence intervals
across chains.  The dashed line
is the independent continuum spectral quantum result,
Eq.~\eqref{eq:blk_harm_pinv_exact}.}
\end{figure*}

The harmonic BLK reference establishes that most of the continuum
quantum probability lies in the Gaussian-invalid region.
The unmodified pre-mapping prescription does not define a global
normalized density at $20$ K: the local Gaussian is undefined in
a region carrying approximately $93\%$ of the exact quantum weight.  A distinct, normalized Hessian-clipped
pre-mapping control can be evaluated for this confined BLK
Hamiltonian, but its radial (and, by COM separability,
full-density) error is $D_{L^1}\simeq1.997$ and it
underestimates $\langle\rho^2\rangle$ ($0.284$
rather than $5.327$ nm$^2$).  Clipping therefore restores a normalizable density, but not
quantitative accuracy (Supplemental
Sec.~S12). The globally pre-caustic soft-Coulomb models
in Sec.~\ref{sec:exact4d_mapping}
supply complementary accuracy tests.
For the distinct periodic moir\'e-plus-wall Hamiltonian,
Eq.~\eqref{eq:pair_pinv_256} remains a finite-$P$
result.  Both models exhibit predominantly invalid occupation, at finite
$P$ in the periodic case and in the continuum quantum reference
for the confined pair.

\section{Discussion}
\label{sec:discussion}

The first fixed-endpoint zero mode at $\zeta=1$ marks the
existence boundary of the unmodified local Gaussian. It provides
no guarantee of density accuracy. In the periodic benchmarks,
substantial pre-caustic errors remain after discretization and
sampling effects have been isolated (Secs.~IV and VII). The coupled
soft-Coulomb benchmark (Sec.~VIII\,B) likewise exhibits large joint-density
errors despite global Gaussian existence. In its unequal-confinement
scan, the unmodified pre-mapping density predicts the wrong sign of
$\langle\mathbf R\cdot\boldsymbol\rho\rangle$ at $27$, $30$, $36$,
and $40$ K, but the correct sign at $50$ and $65$ K. Clipping
reduces the density error and corrects the sign at $40$ K, but not
at the three lower temperatures (Supplemental Table~S17).
These comparisons test the tensorial pre-mapping weight derived
within the local-jet class in Sec.~II.

The numerical final mapping reconstructed from Ref.~\cite{Sadhasivam2026}
uses nonnegative curvatures and a minimum-zero energy convention
\cite{SadhasivamData2026}. In the double-well benchmark, it has a larger
$L^1$ error than the clipped pre-map at all eight tested state points
(Supplemental Table~S15). Reference~\cite{Sadhasivam2026} reports good
agreement for potentials with harmonic support (Morse and deep double
well), while noting errors for the pure quartic and shallow double well.
Our scan includes $\beta=1$ and additional pre-caustic temperatures
not in the deposited double-well curves. In the separable interacting
model, the final mapping improves on both pre-maps at $27$, $30$,
and $36$ K, but has a larger error than the clipped pre-map at $40$ K
and both pre-maps at $50$ K (Table~\ref{tab:separable4d_accuracy}).
Thus the effect of final mapping depends on the Hamiltonian,
temperature, and comparison prescription. The energy origin also matters:
a constant shift $V\mapsto V+C$ changes the normalized mapped
density when the response varies spatially.

Location and occupation are distinct diagnostics. In the asymmetric
periodic landscape, a stationary-point survey misses the first caustic
(Sec.~V), and a geometrically extensive invalid region may carry very
little quantum probability (Sec.~VI). Conversely, the original periodic
moir\'e-plus-wall model places $92.5\%$ of its $P=256$ bead marginal in
the invalid region. In the distinct harmonically confined BLK model,
the continuum quantum occupation is $p_{\rm inv}^{\rm QM}=0.928645$
at $20$ K, consistent with independent PI-QMC at $P=2048$ and $4096$.
Negative radial BLK curvature drives the predominantly radial-relative
instability in the original periodic model.

These findings suggest a practical sequence: survey the mass-weighted
Hessian, test pre-caustic density accuracy against independent quantum
references, and quantify invalid-region occupation. Discretization and
sampling errors should be assessed separately. Our benchmarks use constant
isotropic particle masses and concern equilibrium position statistics,
not material-specific predictions or real-time dynamics. The coupled
four-coordinate tests concern pre-mapping, whereas final mapping is tested
in the separable interacting model. The original periodic-pair occupation
is a finite-$P$ result.

\section{Conclusions}
\label{sec:conclusions}

This work develops a mass-weighted tensorial extension of a renormalized
local-harmonic approximation for multidimensional quantum equilibrium
statistics. The construction preserves the scalar limit, accommodates
unequal masses, and reproduces the exact quantum density for
positive-definite quadratic confinement. Analytical stability criteria,
independent quantum references, and path-integral Monte Carlo calculations
allow Gaussian existence to be assessed separately from quantitative
density accuracy.

The periodic benchmarks show that local Gaussian existence is not
sufficient for accuracy: in the triangular potential at $\beta=2.5$,
the integrated density error ($L^1$) is $0.117$ before the first
caustic and remains $0.073$ after curvature clipping. In the asymmetric landscape, the first caustic lies away
from stationary points, demonstrating the need to examine the full
Hessian field. Beyond the caustic, geometric invalidity need not
imply appreciable equilibrium occupation: at $\beta=3.0$, about
$11\%$ of the periodic cell is Gaussian-invalid but carries only
$0.06\%$ of the exact quantum probability.

The interacting benchmarks establish that these distinctions persist
beyond single-particle systems. At $40$ K, the unmodified and clipped
pre-mapping densities of the coupled four-coordinate electron--hole
model have $L^1$ errors of $0.763$ and $0.547$, although the unmodified
Gaussian exists everywhere. Subsequent harmonic mapping, tested in a
separate exactly separable interacting model, improves accuracy in some
regimes but not uniformly. In the distinct harmonically confined
bilayer-Keldysh pair at $20$ K, about $93\%$ of the continuum quantum
probability lies where the unmodified local Gaussian is undefined.
These equilibrium benchmarks, with constant isotropic particle masses,
do not constitute material-specific or dynamical predictions, nor do
they validate a general coupled final mapping. Together, they establish
that Gaussian existence, density accuracy, and equilibrium occupation
must be assessed separately: local stability alone cannot establish
the reliability of a local-harmonic approximation.

\begin{acknowledgments}

The author gratefully acknowledges Magdalena Popielska (Birowska), for valuable
discussions, encouragement, and support.

During the preparation of the original September 2026 manuscript,
OpenAI ChatGPT and Anthropic's Claude were used for language editing
to improve grammar, spelling, and rhythm.
They were not used to generate scientific content or to select
or suggest references for that submission. Exact model versions
for individual sessions were not recorded. The author wrote the
original manuscript, independently checked the AI-assisted prose,
and reviewed its final text in full.

\end{acknowledgments}

\section*{AI Use Disclosure}

The center-of-mass PI-QMC infrastructure is documented in
Refs.~\cite{Jarzynka2026COM,JarzynkaCode2026};
the interacting electron--hole results use a validated
two-particle sampler~\cite{JarzynkaData2026}.
OpenAI Codex assisted with debugging and optimization.
The revision uses independent spectral references,
archived inputs and PI-QMC convergence checks to validate
the numerical results.

\section*{Data and code availability}

The original periodic benchmarks and moir\'e-plus-wall
electron--hole calculation are archived in the public repository
\url{https://github.com/jrjarzynka/gaussian-caustics-pimc}
(releases \texttt{v1.0.1--v1.0.2}) and the associated
original Zenodo record~\cite{JarzynkaData2026}.
The quantum-reference and PI-QMC validation package
was published as version \texttt{1.1} of the same Zenodo
record family:
\url{https://doi.org/10.5281/zenodo.24293468}.
The central and coupled soft-Coulomb validation data
were released in Zenodo version \texttt{1.2}:
\url{https://doi.org/10.5281/zenodo.24449033}.
The six-temperature soft-Coulomb scan and the corresponding
clipping controls were published in version \texttt{1.3}:
\url{https://doi.org/10.5281/zenodo.24514425}
(concept DOI \url{https://doi.org/10.5281/zenodo.22668089}).
Version-specific validation records are cited in
Refs.~\cite{JarzynkaDataRevision2026,JarzynkaDataV12_2026,JarzynkaDataV13_2026,JarzynkaDataV14_2026}.
The archived \texttt{v1.1} numerical ZIP contains exact
interacting four-coordinate mapping tests, the
harmonic BLK spectral reference, the two-body sampler
sources, full seed schedules, 56 independent chain records,
and a standalone verification script reproducing
all seven PI-QMC resolutions and six mapping comparisons.
The same revision ZIP is available from the companion
GitHub release
\url{https://github.com/jrjarzynka/gaussian-caustics-pimc/releases/tag/v1.1}.
The published Zenodo \texttt{v1.2} archive
\texttt{EW12582\_SOFT\_COULOMB\_VALIDATION\_v1.2.zip}
contains the original central soft-Coulomb benchmarks,
the coupled 40\,K quantum density, their convergence
controls, 48 PI-QMC chain summaries and
\texttt{verify\_soft\_coulomb\_archive.py}.
Version \texttt{1.3} preserves the 25 files of version
\texttt{1.2} and adds
\path{EW12582_ADDITIONAL_REVISION_CONTROLS_v13_FOR_ZENODO.zip},
including all six temperatures of Supplemental Table~S17,
the 30 and 36\,K reference arrays, coupled and BLK
Hessian-clipped pre-mapping controls, the direct tensor
versus factorized test, and executable verification scripts.
Detailed model parameters appear in the Supplemental Material.
Version \texttt{1.4} preserves all 26 files of version \texttt{1.3}
and adds the scalar clipped pre-mapping control of Supplemental
Table~S15, including the validation script, JSON results and
grid-refinement check, in
\path{EW12582_S15_CLIPPED_PREMAP_VALIDATION.zip}:
\url{https://doi.org/10.5281/zenodo.24543164}.

\end{document}


\title{Supplemental Material for ``Local Stability Does Not Guarantee Quantum
Accuracy: Gaussian Caustics in Multidimensional and Interacting Systems''}
\author{Jaros{\l}aw R. Jarzynka}
\affiliation{Faculty of Physics, University of
Warsaw, Pasteura 5, PL-02-093 Warsaw, Poland}
\date{November 30, 2026}
\maketitle

This Supplemental Material documents the numerical methods, convergence
checks, and supporting benchmarks. Sections~S1--S8 establish the
periodic quantum references, PI-QMC sampling accuracy, Hessian analysis,
and robustness of the original interacting-pair occupation result.
Sections~S9--S10 identify the scalar pre-mapping expression and reconstruct
the deposited final-mapping data. Section~S11 tests final mapping in a
separable interacting four-coordinate model; Sec.~S12 examines an
independently solved, harmonically confined bilayer-Keldysh pair.
Section~S13 describes the archived data and reproduction procedures.
Sections~S14--S15 document the scalar double-well controls and the
central and COM--relative coupled soft-Coulomb benchmarks.
The wall-sensitivity test in Sec.~S7 changes only the wall length in
the original periodic moir\'e-plus-wall Hamiltonian, not the confined
harmonic model.

\section{Periodic quantum references and finite-\texorpdfstring{$P$}{P}
implementation}

For both dimensionless periodic benchmarks we used
$\mathbf G_1=(1,0)$, $\mathbf G_2=(-1/2,\sqrt{3}/2)$, and
$\mathbf G_3=-(\mathbf G_1+\mathbf G_2)$, with direct primitive vectors
specified by $B^{\mathsf T}A=2\pi I$ for
$B=(\mathbf G_1,\mathbf G_2)$.  The continuum thermal reference was obtained by diagonalizing the
plane-wave Bloch Hamiltonian at each point of a midpoint
Brillouin-zone grid
$k_u,k_v=(j+1/2)/N_k-1/2$.  The reciprocal basis preserves symmetry by retaining integer pairs $(n_1,n_2)$ satisfying
$n_1^2+n_2^2-n_1n_2\le K_{\max}^2$.
Production settings $(K_{\max}^2,N_{\rm basis},N_k)$ were
$(81,301,16)$ for the triangular benchmark and $(100,367,16)$ for the
asymmetric benchmark.  For the asymmetric case, increasing
$K_{\max}^2$ from 81 to 100 at $N_k=12$ changed all tabulated energies
and point densities by at most $1.19\times10^{-7}$, while increasing
$N_k$ from 12 to 16 at $K_{\max}^2=100$ changed them by at most
$7.17\times10^{-12}$.

For the pre-caustic triangular benchmark (Fig.~2 of the main text), exact
Brillouin-zone calculations were evaluated at the fixed set
$\beta=0.50,0.80,1.00,1.30,1.60,1.90,2.10,2.25,2.35,2.42,2.48,2.50,2.54$.
All 13 points lie below $\beta_c=2.5650996603$.  Across these anchors, the largest change in the continuum density
(in $L^1$) upon basis refinement was
$4.53\times10^{-7}$ and the largest $k$-grid change was
$2.79\times10^{-11}$.  The values at $\beta=0.5,1.0,1.9,2.5$ agree to
floating-point roundoff
with an earlier evaluation of the same anchors.  No $\Gamma$-sector
calculation is used.

\paragraph*{Independent triangular clipping and density-resolution control.}
At $\beta=2.5$, we independently reconstructed the Bloch-averaged
position density using $K_{\max}^{2}=81$, 301 plane waves,
and a $16\times16$ midpoint Brillouin-zone grid.
Fourier reconstruction on a $512\times512$ uniform
reduced-coordinate grid gives
$\langle V\rangle_{\rm ex}=0.712951818447$ and
$\langle V\rangle_{\rm SPLH}=0.836975604153$,
reproducing the original energy values.
The fine-grid normalized-density $L^1$ discrepancy is
$0.117466$ for the original analytically continued pre-mapping
density; exact aggregation into $16\times16$ spatial bins yields
$0.115051$, as expected for the coarser finite-bin statistic.
The bin-integrated statistic and the fine-grid $L^1$ integral
measure discrepancies at different spatial resolutions.
As a separate control, we replace each negative Hessian
eigenvalue by zero \emph{in both} the
$\Xi_\beta$ and $\Phi_\beta$ response functions before
computing the pre-mapping density.  This gives
$L^1=0.072638$ on the fine grid and $0.068502$
after $16\times16$ bin integration.
Refining from a $320\times320$ to $512\times512$ grid
changes these fine-grid errors by less than $9\times10^{-7}$;
the $K_{\max}^{2}=49$, $N_k=12$ spectral control agrees
to better than $2\times10^{-8}$ in the fine-grid errors.
Clipping changes the approximation but does not change the
zero-mode boundary of the unmodified Gaussian.
This is a Hessian-clipped \emph{pre-mapping} control, not
the separately reconstructed scalar final-mapping prescription.

The deterministic primitive finite-$P$ calculation uses the same
Bloch basis and a $16\times16$ midpoint grid.  For each Bloch vector and
$\tau=\beta/P$, the symmetric transfer matrix
\begin{equation}
B_\tau=e^{-\tau V/2}e^{-\tau T(\mathbf k)}e^{-\tau V/2}
\end{equation}
was diagonalized and $\operatorname{Tr}B_\tau^P$ and
$\operatorname{Tr}(VB_\tau^P)$ were evaluated with logarithmic
rescaling.  At $\beta=2.70$, calculations for
$P=16,32,64,128$ give
$|\langle V\rangle_P-\langle V\rangle_\infty|\propto P^{-1.99799}$.
At $P=64$, the remaining basis and $k$-grid changes are below
$8.79\times10^{-9}$ and $2.0\times10^{-15}$, respectively.  The exact
single-bead marginal was analytically integrated into the same
registered $16\times16$ reduced-coordinate bins used for PI-QMC.  Its
$L^1$ distance from the continuum density is
$1.6442149\times10^{-4}$; normalization and imaginary-residual checks
are below $8\times10^{-16}$.

The periodic primitive measure is implemented on the infinite
covering plane, not as a one-cell torus with minimum-image springs.
A simultaneous translation of every bead by one Bravais lattice vector
is an exact discrete symmetry, so normalized per-cell observables are
understood on the quotient by this common lattice translation.  Equivalently, one bead can be restricted to the home primitive cell
while all other bead coordinates remain in $\mathbb R^2$, with closure $\mathbf r_P=\mathbf r_0$.
By Bloch decomposition this is the coordinate-space representation of
the same Brillouin-zone-averaged finite-$P$ transfer trace used above.
In the production JIT kernel, path coordinates remain unwrapped; the
potential lookup alone reduces fractional lattice coordinates modulo
one, spring differences use raw Cartesian neighboring-bead separations,
and the stored coordinates are wrapped only when cell-periodic
observables are accumulated.  Thus no independent bead-wise wrapping
or minimum-image kinetic convention enters the sampled action.

The independent pre-caustic PI-QMC validation uses $\beta=2.70$,
$P=64$, and a periodic $512\times512$ potential grid.  The archived
publication density ensemble consists of 16 independent chains (seeds
131001--131016), each with 40000 sweeps, 8000 discarded sweeps, and
storage every five sweeps.  The local and global proposal standard
deviations are 0.28349033 and 5.00686165 in the reduced length units of the
benchmark; post-burn-in acceptance
ranges are 0.66605--0.66681 and 0.19981--0.22050.

A separate, predeclared energy check used 16 longer independent
chains (seeds 132001--132016), each with 160000 sweeps,
a 32000-sweep primary discarded prefix, and storage every five sweeps.
The Hamiltonian, numerical grid, proposals, periodic-coordinate
convention, initialization, sampler, and estimators were unchanged.  Treating the 16 independent chain means as statistical observations gives
\[
\overline E=0.6584858042,\qquad
\mathrm{SEM}=0.0034833653,
\]
and the two-sided 95\% Student-$t$ interval (15 degrees of freedom) is
$[0.6510611869,0.6659104215]$.  Relative to the deterministic finite-$P$
target $E_\star=0.6567185986$, this gives $t_\star=+0.5073$.
Discarded prefixes of 48000 and 64000 sweeps give $t_\star=-0.0918$
and $+0.0854$, respectively.  The paired second-half-minus-first-half
comparison gives $t=1.8286$ and a 95\% interval
$[-0.0020307,0.0265560]$, which includes zero.  An earlier, shorter exploratory ensemble with otherwise identical
settings gave a $+2.18$-SEM deviation from the finite-$P$ target.
The predeclared longer-chain check does not reproduce that deviation.

For the density comparison, the finite-sample $L^1$ floor was
estimated with 200000 centered whole-chain residual-bootstrap
replicates under the exact finite-$P$ null at $P=64$.  Complete
chain histograms, rather than beads or individual sweeps, are resampled.
Because centering empirical residuals reduces their variance by
$(n-1)/n$, the residual vectors are multiplied by
$\sqrt{16/15}$ before resampling.  For each replicate the reported null
statistic is evaluated directly as the $L^1$ norm of the mean resampled
residual vector.  The calculation requires neither a synthetic probability histogram
nor projection onto a probability simplex.  At the
primary $16\times16$ resolution, the observed PI-QMC distance is $0.0200580$,
the corrected
null median is $0.0210275$, the central 95\% null range is
$[0.0129150,0.0337115]$, and the upper-tail null probability is
$p_{\rm null}=0.5758$.  Repeating the analysis at $8\times8$,
$16\times16$, and $32\times32$ bins gives observed PI-QMC distances
$0.0177260$, $0.0200580$, and $0.0219996$, with corrected null
probabilities $0.4724$, $0.5758$, and $0.6070$.  The corresponding SPLH
distances are
$0.0909857$, $0.0939102$, and $0.0952274$, all above the 99\% upper
sampling-floor quantile.  The $32\times32$ histograms were recovered by
deterministic replay of the same publication trajectories; For all 16 chains, $2\times2$ rebinning reproduced the archived
$16\times16$ full-, first-half-, and second-half histograms exactly.  No new density ensemble was introduced.

\section{Full-field Hessian convergence}

Table~\ref{tab:hscan} shows that the symmetric triangular benchmark
retains the exact global minimum $-3/2$ at the symmetry-related saddle
for every grid, whereas the asymmetric minimum approaches the continuous-optimization
result under refinement.

\begin{table}[t]
\caption{Grid convergence of the minimum Hessian eigenvalue and the fraction
$f_-$ of the primitive cell containing at least one negative eigenvalue.}
\label{tab:hscan}
\centering
\begin{tabular}{rcccc}
\toprule
$N$ & $\kappa_{\min}^{\rm tri}$ & $f_-^{\rm tri}$ & $\kappa_{\min}^{\rm asym}$ &
$f_-^{\rm asym}$\\
\midrule
128 & -1.500000000 & 0.766907 & -1.342166987 & 0.775330 \\
256 & -1.500000000 & 0.766586 & -1.342166987 & 0.775574 \\
512 & -1.500000000 & 0.766369 & -1.342192423 & 0.775532 \\
1024 & -1.500000000 & 0.766303 & -1.342194679 & 0.775533 \\
2048 & -1.500000000 & 0.766297 & -1.342198480 & 0.775515 \\
\bottomrule
\end{tabular}
\end{table}

Continuous multistart optimization gives the values in
Table~\ref{tab:hopt}.  The vanishing potential gradient in the
triangular case identifies the saddle, while the asymmetric extremum
has $\|\nabla V\|\simeq0.50006$ and is therefore unambiguously
nonstationary.

\begin{table}[t]
\caption{Continuous optimization of the global minimum of the lowest Hessian
eigenvalue.}
\label{tab:hopt}
\centering
\begin{tabular}{lccccc}
\toprule
Benchmark & $\kappa_{\min}^{\rm global}$ & $\beta_c^{\rm global}$ & $s$ & $t$ &
$\|\nabla V\|$\\
\midrule
Triangular & -1.5000000000 & 2.5650996603 & 0.500000 & 0.000000 & 2.12115e-16 \\
Asymmetric & -1.3421987532 & 2.7116988514 & 0.499437 & 0.462535 & 0.50006 \\
\bottomrule
\end{tabular}
\end{table}

\section{Mode attribution and Hessian-only reclassifications}

For each $P=256$ bead, the normalized eigenvector $q_{\min}$ of the
full mass-weighted Hessian was used to evaluate the
projected curvature contributions
$c_X=q_{\min}^{T}W_Xq_{\min}$.  Tables~\ref{tab:modecurv} and
\ref{tab:modeoverlap}
give pooled medians and intervals from the 5th to the 95th percentile.  In the subset with $\zeta>5$, the unstable mode is predominantly
radial-relative: the median $O_\rho$ is 0.99930 for
$\zeta>5$, while the median BLK contribution is negative and the median
moir\'e contribution is positive along the same full-system mode.

\begin{table}[t]
\caption{Curvature contributions projected onto the full-system
unstable mode. Values are in ${\rm eV\,nm^{-2}}m_0^{-1}$
and are reported as median [5th,95th percentile].}
\label{tab:modecurv}
\centering
\begin{tabular}{lccc}
\toprule
Subset & $c_{\rm BLK}$ & $c_{\rm moir\acute e}$ & $c_{\rm wall}$\\
\midrule
all beads & $-0.12395$ [$-0.27519,1.18\!\times10^{-6}$] & $0.00807$
[$-5.56\!\times10^{-4},0.01410$] & $1.52\!\times10^{-7}$
[$1.09\!\times10^{-16},2.63\!\times10^{-5}$]\\
$\zeta\ge1$ & $-0.13649$ [$-0.27564,-0.02195$] & $0.00849$
[$-7.69\!\times10^{-4},0.01419$] & $2.18\!\times10^{-7}$
[$6.39\!\times10^{-10},2.88\!\times10^{-5}$]\\
$\zeta>5$ & $-0.13923$ [$-0.27573,-0.02643$] & $0.00858$
[$-2.22\!\times10^{-4},0.01421$] & $2.20\!\times10^{-7}$
[$8.00\!\times10^{-10},2.49\!\times10^{-5}$]\\
\bottomrule
\end{tabular}
\end{table}

\begin{table}[t]
\caption{Conditional squared mode overlaps, reported as median [5th,95th
percentile].}
\label{tab:modeoverlap}
\centering
\begin{tabular}{lccc}
\toprule
Subset & $O_\rho$ & $O_\theta$ & $O_{\rm COM}$\\
\midrule
all beads & $0.99905$ [$4.00\!\times10^{-6},0.99994$] & $6.80\!\times10^{-5}$
[$1.23\!\times10^{-7},0.00635$] & $6.76\!\times10^{-4}$
[$3.00\!\times10^{-5},0.999995$]\\
$\zeta\ge1$ & $0.99926$ [$0.93829,0.99995$] & $8.88\!\times10^{-5}$
[$4.38\!\times10^{-7},0.00696$] & $5.22\!\times10^{-4}$
[$2.76\!\times10^{-5},0.05195$]\\
$\zeta>5$ & $0.99930$ [$0.95618,0.99995$] & $8.97\!\times10^{-5}$
[$5.64\!\times10^{-7},0.00637$] & $4.95\!\times10^{-4}$
[$2.71\!\times10^{-5},0.03645$]\\
\bottomrule
\end{tabular}
\end{table}

For each bead, the projected contributions sum to the full-mode
curvature to numerical roundoff, with maximum absolute residual $1.4\times10^{-15}$.
Table~\ref{tab:Hessian-only} reports Hessian-only reclassifications
of the \emph{same configurations sampled from the full Hamiltonian};
these are not equilibrium probabilities of modified Hamiltonians.

\begin{table}[t]
\caption{Hessian-only reclassification over the finite-$P$ ladder.
The confidence interval is a 95\% whole-chain bootstrap interval for $p_{\rm
inv}$.}
\label{tab:Hessian-only}
\centering
\small
\begin{tabular}{rlllc}
\toprule
$P$ & Hessian used for classification & $p_{\rm inv}$ & 95\% CI &
$f_{\zeta>5}$\\
\midrule
64 & full & 0.889604 & [0.888936,0.890210] & 0.870283 \\
64 & full minus wall & 0.889605 & [0.888939,0.890210] & 0.870650 \\
64 & full minus BLK & 0.262201 & [0.258542,0.265569] & 0.002628 \\
64 & BLK-only & 0.880080 & [0.879536,0.880634] & 0.875461 \\
64 & moir\'e-only & 0.262386 & [0.258874,0.265730] & 0.002697 \\
64 & wall-only & 0.000000 & [0.000000,0.000000] & 0.000000 \\
128 & full & 0.916067 & [0.915687,0.916444] & 0.899191 \\
128 & full minus wall & 0.916067 & [0.915691,0.916450] & 0.899565 \\
128 & full minus BLK & 0.272759 & [0.269504,0.275909] & 0.002821 \\
128 & BLK-only & 0.909110 & [0.908655,0.909593] & 0.904516 \\
128 & moir\'e-only & 0.272928 & [0.269588,0.276109] & 0.002892 \\
128 & wall-only & 0.000000 & [0.000000,0.000000] & 0.000000 \\
256 & full & 0.924852 & [0.924039,0.925463] & 0.908771 \\
256 & full minus wall & 0.924854 & [0.924014,0.925470] & 0.909153 \\
256 & full minus BLK & 0.278547 & [0.272248,0.283494] & 0.002958 \\
256 & BLK-only & 0.918495 & [0.917949,0.918938] & 0.913972 \\
256 & moir\'e-only & 0.278716 & [0.272256,0.283625] & 0.003044 \\
256 & wall-only & 0.000000 & [0.000000,0.000000] & 0.000000 \\
\bottomrule
\end{tabular}
\end{table}

The wall-only Hessian yields no invalid configurations at any tested
$P$. The BLK-only classification closely follows the full result,
whereas the moir\'e-only classification identifies a shallower invalid
subset with negligible weight at large $\zeta$.

\begin{figure}[tb]
\centering
\includegraphics[width=0.90\textwidth]{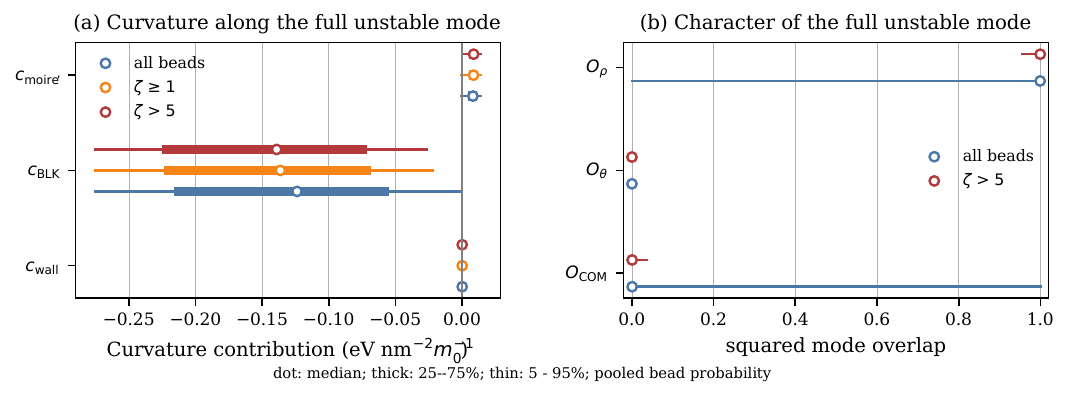}
\caption{\label{fig:sm_pair_mode}
Mode attribution for the original periodic-moir\'e-plus-wall
electron--hole model (in-phase landscapes) at $P=256$.
(a) Additive curvature contributions from the moir\'e,
BLK and wall Hessians, projected onto the
lowest-eigenvalue mode of the full mass-weighted Hessian.
(b) Squared overlaps with the radial-relative,
tangential-relative, and center-of-mass subspaces.
Symbols mark pooled medians; thick and thin intervals span the
25th--75th and 5th--95th percentiles, respectively. All analyses
use configurations sampled from the full Hamiltonian.
}
\end{figure}

\begin{figure}[tb]
\centering
\includegraphics[width=0.94\textwidth]{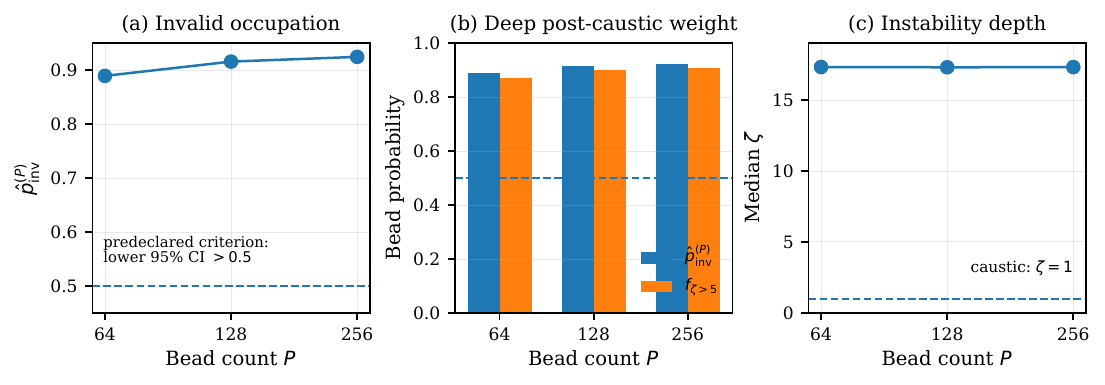}
\caption{\label{fig:sm_pair_occupation}
Finite-$P$ occupation of the Gaussian-invalid region for the
original periodic-moir\'e-plus-wall Hamiltonian:
(a) $p_{\rm inv}$; (b) comparison with the deep
$\zeta>5$ tail; and (c) chain-median instability parameter.
The figure retains the original bootstrap realization; Table~S5
reports the alternative archived realization used in main-text
Table~II. Both describe the same finite-$P$ ensemble, not a
continuum extrapolation.
}
\end{figure}

The two predeclared finite-$P$ occupation criteria were
$|\widehat p_{\rm inv}^{(256)}
-\widehat p_{\rm inv}^{(128)}|\leq0.02$ and a
lower $95\%$ whole-chain bootstrap confidence bound
for $\widehat p_{\rm inv}^{(256)}$ above $0.5$.
These criteria test classification robustness, not convergence to
the continuum. Figure~\ref{fig:sm_pair_occupation}(a) marks the
second threshold.

The full-Hamiltonian occupation intervals in Table~S5 use
10000 whole-chain bootstrap replicates with seed $870000+P$.
Main-text Table~II uses these intervals, calculated from the
original archived chain means.

\section{Production-chain robustness}

Table~\ref{tab:chainrobust} summarizes temporal-half, integrated
autocorrelation, effective-sample-size, and leave-one-out diagnostics
for the ten production chains at each bead count.  Integrated autocorrelation times and effective sample sizes (ESS)
are estimated with an FFT initial-positive-sequence diagnostic.
Uncertainties reported in the main text use the whole-chain bootstrap.

\begin{table}[t]
\caption{Summary of production-chain robustness diagnostics.  The sign column gives the counts of negative and positive
second-half-minus-first-half differences across chains.}
\label{tab:chainrobust}
\centering
\begin{tabular}{rcccccc}
\toprule
$P$ & mean $p_{\rm inv}$ & mean $H2-H1$ & signs $-/+$ & mean IAT & mean ESS &
max leave-one-out shift\\
\midrule
64 & 0.889604 & -9.806e-04 $\pm$ 7.967e-04 & 6/4 & 2.01 & 1133 & 2.160e-04 \\
128 & 0.916067 & -4.743e-04 $\pm$ 4.968e-04 & 6/4 & 2.37 & 966 & 1.106e-04 \\
256 & 0.924852 & -7.514e-04 $\pm$ 3.989e-04 & 7/3 & 3.31 & 689 & 3.488e-04 \\
\bottomrule
\end{tabular}
\end{table}

The $P=256$ production ensemble shows a small negative mean
difference between halves, but no individual chain dominates the
aggregate: the maximum
leave-one-out displacement is $3.49\times10^{-4}$, smaller than the
whole-chain bootstrap half-width.  This observation motivated the
independent long-chain check below.

\section{Independent \texorpdfstring{$P=256$}{P=256} long-chain stationarity
check}
\label{sec:longchain}

Four new independent chains (seeds 912560--912563), each 240000 Monte
Carlo steps long, were generated with the unchanged production
Hamiltonian, move set, and observable definitions.  Configurations were
stored every 20 steps.  Table~\ref{tab:longburn} shows the sensitivity
to three predeclared discarded prefixes.  The chains are the independent statistical units. The intervals for
the difference between halves are Student-$t$ intervals with three
degrees of freedom.

\begin{table}[t]
\caption{Burn-in sensitivity of the independent four-chain $P=256$ stationarity
check.}
\label{tab:longburn}
\centering
\small
\begin{tabular}{rccccccc}
\toprule
burn-in & stored & mean $p_{\rm inv}\pm$SEM & mean $H2-H1\pm$SEM & 95\% $t$ CI &
$\zeta_{50}$ & $f_{\zeta>5}$ & $\rho_{50}$ (nm)\\
\midrule
15000 & 11250 & $0.9252216\pm0.000398$ &
$-5.467\!\times10^{-4}\pm1.45\!\times10^{-4}$ &
$[-1.008\!\times10^{-3},-8.59\!\times10^{-5}]$ & 17.3173 & 0.908642 & 1.63788\\
30000 & 10500 & $0.9251645\pm0.000424$ &
$-5.311\!\times10^{-4}\pm2.82\!\times10^{-4}$ &
$[-1.429\!\times10^{-3},3.67\!\times10^{-4}]$ & 17.3171 & 0.908666 & 1.63787\\
60000 & 9000 & $0.9251429\pm0.000362$ &
$-2.185\!\times10^{-4}\pm3.97\!\times10^{-4}$ &
$[-1.484\!\times10^{-3},1.046\!\times10^{-3}]$ & 17.3142 & 0.908645 & 1.63815\\
\bottomrule
\end{tabular}
\end{table}

Increasing the discarded prefix from 15000 to 60000 changes the
aggregate $p_{\rm inv}$ by only $7.87\times10^{-5}$.  With the longest burn-in, the mean difference between halves is
statistically compatible with zero.
The new long-chain mean at the production burn-in differs from the
canonical $P=256$ result by only 0.659 combined standard errors.

The secondary observables show no resolved temporal shift at the
production burn-in, as summarized in Table~\ref{tab:secondary}.
\begin{table}[t]
\caption{Mean chainwise second-half minus first-half changes for secondary
observables in the long-chain check (burn-in 15000).}
\label{tab:secondary}
\centering
\begin{tabular}{lccc}
\toprule
Observable & mean change & SEM & 95\% $t$ CI\\
\midrule
$\zeta_{50}$ & $+0.02055$ & $0.02065$ & $[-0.04518,0.08628]$\\
$f_{\zeta>5}$ & $-2.918\times10^{-4}$ & $3.808\times10^{-4}$ &
$[-1.504\times10^{-3},9.201\times10^{-4}]$\\
median $\rho$ (nm) & $-0.00404$ & $0.00253$ & $[-0.01210,0.00402]$\\
mean $\rho$ (nm) & $-0.00403$ & $0.00226$ & $[-0.01122,0.00317]$\\
\bottomrule
\end{tabular}
\end{table}

The long-chain test passes with a small residual drift. The drift is
statistically detectable at the production 15000-step burn-in but
is small relative to the reported physical effects. It does not alter
the conclusions that approximately 92.5\% of the
$P=256$ bead marginal is Gaussian-invalid, that the instability depth
is $\zeta_{50}\simeq17.3$, or that the sampled pair remains compact.

\begin{figure}[tbp]
\centering
\includegraphics[width=0.98\textwidth]{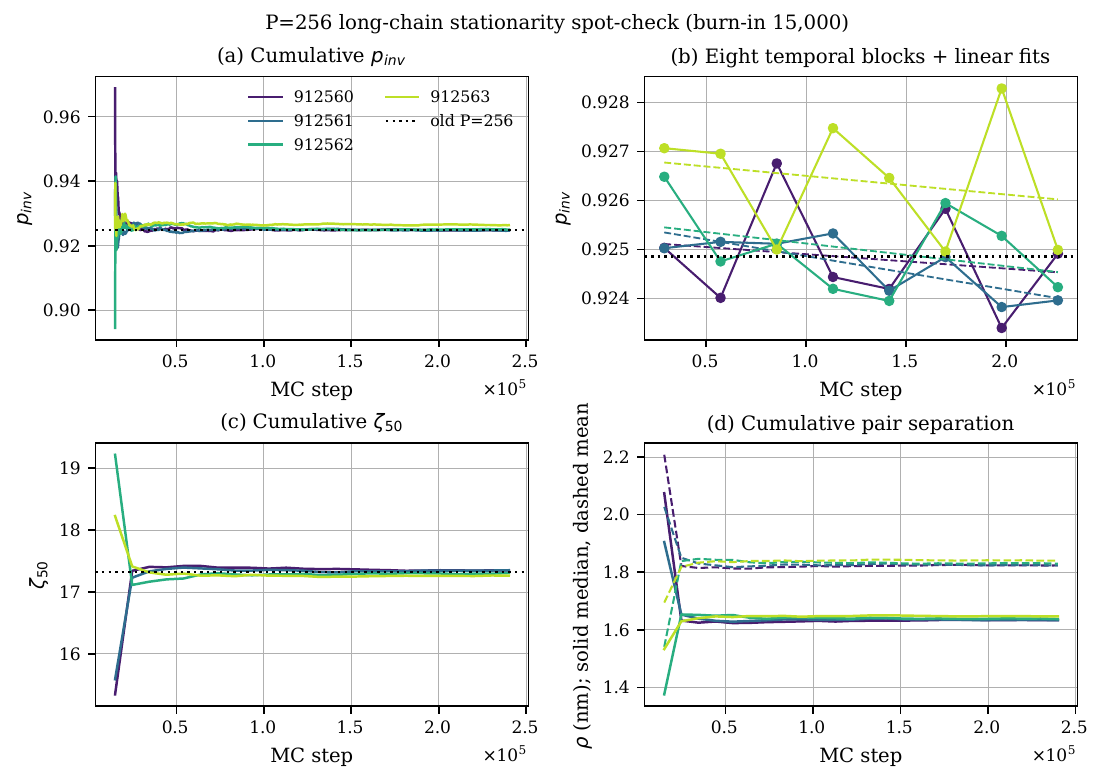}
\caption{Long-chain stationarity diagnostics for the $P=256$ interacting-pair
calculation using the production burn-in of 15000 steps.  (a) Cumulative $p_{\rm
inv}$ for four new independent chains; the horizontal reference marks the
canonical production result.  (b) Eight contiguous temporal blocks with
block-level linear fits.  (c) Cumulative $\zeta_{50}$.  (d) Cumulative median
(solid) and mean (dashed) pair separation.  The small early-time decline in $p_{\rm inv}$ has little effect on
the long-chain mean and is no longer statistically resolved with
a longer burn-in.
}
\label{fig:stationarity}
\end{figure}

\section{Interaction-table edge check}

The periodic two-body JIT kernel evaluates the electron--hole
interaction from a radial table extending to $r_{\max}=80$ nm.  To test
whether outer-table clamping can affect the interacting-pair result, we
evaluated the same-slice separation
\begin{equation}
\rho_{sj}
=
\left|\mathbf r_{e,j}^{(s)}-\mathbf r_{h,j}^{(s)}\right|
\end{equation}
for all stored bead pairs from the four independent $P=256$ long-chain
trajectories of Sec.~\ref{sec:longchain}.  Each trajectory contains 11250 stored
configurations and 256 paired beads per configuration, giving
$2.88\times10^6$ separations per chain and $11.52\times10^6$ in total.

Table~\ref{tab:interaction_edge} gives the seedwise maxima.  The largest
separation over the complete diagnostic ensemble is
\[
\rho_{\max}=11.498694~\mathrm{nm}=0.143734\,r_{\max}.
\]
No sampled pair exceeded 60 nm ($0.75r_{\max}$), 72 nm
($0.90r_{\max}$), 76 nm ($0.95r_{\max}$), or the 80 nm table boundary.
No configuration in this independent long-chain diagnostic ensemble
reaches the interaction-table boundary.

\begin{table}[t]
\caption{Interaction-table edge diagnostic for the four independent
$P=256$ long chains.  Each row contains $2.88\times10^6$ same-slice
bead pairs.  The last column counts pairs above the conservative
60-nm edge gate.}
\label{tab:interaction_edge}
\centering
\begin{tabular}{rccc}
\toprule
seed & $\rho_{\max}$ (nm) & $\rho_{\max}/r_{\max}$ & $N(\rho>60\,\mathrm{nm})$\\
\midrule
912560 & 10.949666 & 0.136871 & 0\\
912561 & 11.498694 & 0.143734 & 0\\
912562 & 10.639728 & 0.132997 & 0\\
912563 & 11.016430 & 0.137705 & 0\\
\midrule
all & 11.498694 & 0.143734 & 0\\
\bottomrule
\end{tabular}
\end{table}

\section{Equilibrium sensitivity to doubling the auxiliary wall scale}
\label{sec:wall30_sensitivity}

To test whether the predominantly Gaussian-invalid occupation depends on the
particular radial confinement scale, we repeated the interacting calculation
at $T=20$ K and $P=256$ with the wall changed from
$0.08\,\mathrm{eV}(\rho/15\,\mathrm{nm})^8$ to
$0.08\,\mathrm{eV}(\rho/30\,\mathrm{nm})^8$.  The amplitude and eighth-power
form were otherwise unchanged.  For the wall term alone, the asymptotic
radial configurational-volume scale therefore increases by a factor of four.
This confinement-sensitivity check samples a distinct Hamiltonian;
it is not a Hessian-only reclassification of existing configurations.

Four independent $240000$-step chains were run with storage every 20 steps.
Two chains (seeds 930300 and 930301) were initialized with a compact pair,
and two (seeds 930302 and 930303) with an intentionally dissociated
$20$-nm separation, beyond the BLK-only outer crossing near $18.7$ nm.  The
primary analysis discards $60000$ steps.  Table~\ref{tab:r30_primary} gives
the chainwise retained-sample statistics.

\begin{table}[h!]
\caption{Primary $R_{\rm wall}=30$ nm sensitivity statistics at $P=256$ and
$T=20$ K.  Each chain contributes 9000 stored configurations after the
$60000$-step discarded prefix.  The no-wall column re-evaluates the stability
Hessian on the same sampled configurations after removing only the wall
curvature.}
\label{tab:r30_primary}
\centering
\small
\begin{tabular}{rccccc}
\toprule
seed & start & $\widehat p_{\rm inv}^{(256)}$ & no-wall Hessian & $\zeta_{50}$ &
mean $\rho$ (nm)\\
\midrule
930300 & compact     & 0.925875 & 0.925875 & 17.2753 & 1.8347\\
930301 & compact     & 0.925791 & 0.925791 & 17.2372 & 1.8404\\
930302 & dissociated & 0.926039 & 0.926039 & 17.2782 & 1.8364\\
930303 & dissociated & 0.924240 & 0.924240 & 17.3142 & 1.8264\\
\bottomrule
\end{tabular}
\end{table}

The four independent chain means give
\begin{equation}
\widehat p_{\rm inv}^{(256)}=0.9254860\pm0.0004186,
\end{equation}
where the uncertainty is the between-chain SEM.  The corresponding 95\%
Student-$t$ interval with three degrees of freedom is
$[0.9241537,0.9268183]$.  The chain-mean instability-depth statistics are
$\zeta_{50}=17.2762$ and $f_{\zeta>5}=0.909307$.  The mean chain-median
separation is $1.64274$ nm and the mean separation is $1.83446$ nm.  The
largest retained same-slice separation over all four chains is $11.8847$ nm;
no retained pair exceeds either 15 nm or the BLK-only outer-crossing scale
$18.7$ nm.

The compact-start chains have mean
$\widehat p_{\rm inv}^{(256)}=0.925833$, while the dissociated-start chains
have mean $0.925139$, a start-class difference of $-6.94\times10^{-4}$.
With only two chains in each initialization class, the comparison
serves as a descriptive mixing diagnostic, not a formal hypothesis
test. The retained occupation statistics show no distinct dissociated
branch.

The result is insensitive to the discarded prefix.  Averaging the four chain
means gives $\widehat p_{\rm inv}^{(256)}=0.925538$, $0.925556$, and
$0.925486$ for discarded prefixes of $15000$, $30000$, and $60000$ steps,
respectively.  Eight contiguous blocks over the primary retained interval
give four-chain mean invalid fractions between 0.924923 and 0.926696, with no
common monotonic trend.  Removing only the wall curvature from the stability
Hessian leaves the classification unchanged to the displayed precision for
every chain and every primary block.  These diagnostics indicate that predominantly invalid finite-$P$
occupation is insensitive to the tested twofold increase in the wall
length. They do not establish invariance under arbitrary confinement.

\section{Detailed local-anharmonicity matching test}

For the two scalar-mass Fourier benchmarks, we tested whether the
Gaussian-existence parameter can be supplemented by inexpensive local
Taylor diagnostics.  For a local Hessian eigenvalue $\kappa_a$ define
\begin{equation}
\Xi_a=
\begin{cases}
\tanh(\beta\hbar\sqrt{\kappa_a/M}/2)/(\beta\hbar\sqrt{\kappa_a/M}/2), &
\kappa_a>0,\\
\tan(\beta\hbar\sqrt{-\kappa_a/M}/2)/(\beta\hbar\sqrt{-\kappa_a/M}/2), &
\kappa_a<0,
\end{cases}
\end{equation}
and
\begin{equation}
F_\beta(\kappa_a)=\frac{\Xi_a-1}{\kappa_a},
\qquad
\sigma_a^2=-\frac{F_\beta(\kappa_a)}{\beta}.
\end{equation}
The zero-curvature limit is
$\sigma_a^2\to\beta\hbar^2/(12M)$.  With directional derivatives
$T^{(3)}_{aaa}$ and $T^{(4)}_{aaaa}$ along local Hessian eigenmode $a$,
we form
\begin{align}
\varepsilon_{3a}(\mathbf r)&=\frac{\beta}{6}|T^{(3)}_{aaa}|\sigma_a^3,\\
\varepsilon_{4a}(\mathbf r)&=\frac{\beta}{24}|T^{(4)}_{aaaa}|\sigma_a^4,
\end{align}
and average the maximum mode contribution with the normalized SPLH
density,
\begin{equation}
\bar\varepsilon_n=\int_{\mathcal A}d\mathbf r\,
P_{\rm SPLH}(\mathbf r)\max_a\varepsilon_{na}(\mathbf r),
\qquad
\bar\varepsilon_{34}=\bar\varepsilon_3+\bar\varepsilon_4.
\end{equation}

Table~\ref{tab:collapse_supp} gives the complete matching test.  The
same-$\beta$ column is the unmatched control; the remaining columns
interpolate the asymmetric benchmark to the value of the listed
diagnostic attained by the triangular benchmark.  None of these scalar diagnostics collapses the energy-error curves
of the two Fourier benchmarks. Two landscapes are insufficient to
establish a general non-collapse result.

\begin{table*}[t]
\caption{Ratio of the triangular to asymmetric signed SPLH
potential-energy error in the limited two-landscape matching test.
``Opposite sign'' is shown instead of assigning a signed ratio.}
\label{tab:collapse_supp}
\centering
\begin{tabular}{lcccc}
\toprule
$\beta$ (triangular) & same $\beta$ & matched $\zeta$ &
matched $\bar\varepsilon_3$ & matched $\bar\varepsilon_{34}$\\
\midrule
0.5 & 1.42 & 1.19 & 1.13 & 1.14\\
1.0 & 1.31 & 1.27 & 1.25 & 1.25\\
2.0 & opposite sign & opposite sign & opposite sign & opposite sign\\
2.5 & 4.54 & 1.95 & 1.86 & 1.89\\
\bottomrule
\end{tabular}
\end{table*}

\section{Scalar identification and Gaussian fluctuation branches}
\label{sec:scalar_ref15_identity}

The one-dimensional limit of the tensorial density in the main text
corresponds to a specific stage of the construction of Sadhasivam,
Althorpe, and Kapil~\cite{SAK2026}.  For one scalar coordinate
with mass $M$, define
\begin{equation}
\omega^2(x)=\frac{V''(x)}{M},
\qquad
k(x)=\frac{V'(x)}{M},
\qquad
\xi=\frac{\beta\hbar\omega}{2},
\qquad
\Xi=\frac{\tanh\xi}{\xi}.
\end{equation}
The one-dimensional reduction of the main-text tensorial SPLH density is
\begin{equation}
P_{\rm SPLH}(x)
\propto
\sqrt{\Xi(x)}
\exp\!\left\{-\beta\left[
V(x)+\frac{[V'(x)]^2}{2V''(x)}(\Xi-1)
\right]\right\}.
\label{eq:s_scalar_main}
\end{equation}
Equation~\eqref{eq:s_scalar_main} is written in this quotient form only
to expose the correspondence with the published scalar expression.  The
implementation evaluates the regular combination
$F_\beta(\kappa)=(\Xi-1)/\kappa$, using its zero-curvature limit
$F_\beta(0)=-\beta^2\hbar^2/(12M)$, so no numerical $0/0$ is taken when
$V''(x)=0$.
Since
\begin{equation}
\frac{[V'(x)]^2}{2V''(x)}
=
\frac{Mk^2(x)}{2\omega^2(x)},
\end{equation}
Eq.~\eqref{eq:s_scalar_main} can be rearranged exactly as
\begin{align}
P_{\rm SPLH}(x)
\propto{}&
\sqrt{\Xi(x)}
\exp\!\left\{-\beta\left[
V(x)-\frac{Mk^2(x)}{2\omega^2(x)}
\right]\right\}
\nonumber\\
&\times
\exp\!\left\{-\beta
\frac{Mk^2(x)}{2\omega^2(x)}\Xi(x)
\right\}.
\label{eq:s_ref15_renorm}
\end{align}
Apart from the coordinate-independent factor
$\sqrt{M/(2\pi\beta\hbar^2)}$, Eq.~\eqref{eq:s_ref15_renorm} is
precisely the \emph{renormalized distribution before harmonic mapping}
$P_{\rm LH}^{(r)}$ given in the Supplemental Information of Ref.~\cite{SAK2026}.
Thus the non-classical renormalization factor of that work is already
included in the distribution benchmarked here.  The subsequent harmonic
mapping,
\begin{equation}
\frac{Mk^2}{2\omega^2}\longrightarrow V(x),
\end{equation}
which produces the final mapped form
$P_{\rm LH}\propto\sqrt{\Xi}\exp[-\beta V\Xi]$, is
tested separately in the main-text interacting
four-coordinate benchmark by applying the original
one-dimensional rule to exactly separable relative modes.
It is not used for the generic nonseparable periodic SPLH
benchmarks.  The earlier bare expression of
Ref.~\cite{SAK2026} carries the Dirichlet determinant factor
$[\sinh(2\xi)/(2\xi)]^{-1/2}$ in place of the renormalized
$\sqrt{\Xi}$ prefactor and is therefore not the object used here.

As a numerical implementation check of the algebraic identification, we
evaluated the harmonically confined quartic $V(x)=x^2/2+x^4/4$ with
$M=\hbar=1$ from two independently coded but algebraically equivalent
forms, Eqs.~\eqref{eq:s_scalar_main} and~\eqref{eq:s_ref15_renorm}.
Table~\ref{tab:ref15_identity} reports the pointwise agreement on a
20001-point grid over $x\in[-4,4]$.  Agreement to roundoff verifies the algebraic implementation, not
the numerical reproduction of an independently published curve.  The final two
columns separately show that the correctly constructed bare and final
mapped distributions are numerically distinct from the stage used in the
main text.

\begin{table}[t]
\caption{Numerical implementation check of the scalar algebraic
identity.  The first comparison uses two independently coded but
algebraically equivalent forms of the renormalized pre-mapping density;
the last two columns are $L^1$ distances to the correctly constructed
bare and final mapped distributions and demonstrate that those stages are
distinct from the distribution used in the main text.}
\label{tab:ref15_identity}
\centering
\begin{tabular}{cccc}
\toprule
$\beta$ & $\max|P_{\rm SPLH}-P_{\rm LH}^{(r)}|$ &
$D_{L^1}(P_{\rm SPLH},P_{\rm bare})$ &
$D_{L^1}(P_{\rm SPLH},P_{\rm mapped})$\\
\midrule
0.1 & $2.22\times10^{-16}$ & 0.00205 & 0.00208\\
1.0 & $2.22\times10^{-16}$ & 0.05457 & 0.06840\\
10.0 & $1.11\times10^{-16}$ & 0.47950 & 0.50854\\
\bottomrule
\end{tabular}
\end{table}

For the unmodified analytically continued scalar formulas,
the first Gaussian-existence boundary is common to the three
formal stages. For negative curvature write $\xi=i\eta$, so that
\begin{equation}
\Xi(\eta)=\frac{\tan\eta}{\eta},
\qquad
D(\eta)=\left[\frac{\sin(2\eta)}{2\eta}\right]^{-1/2}.
\end{equation}
The formal analytically continued renormalized pre-mapping
and mapped expressions both contain $\sqrt{\Xi}$,
whose first singularity is the pole of $\Xi$ at
$\eta=\pi/2$.  The bare distribution instead contains $D$, whose first
branch singularity is the zero of $\sin(2\eta)$ at the same point.
Thus
\begin{equation}
\eta_c=\frac{\pi}{2}
\quad\Longleftrightarrow\quad
\zeta_c=1
\end{equation}
is the common first zero-mode boundary of the unmodified
local quadratic Gaussian and its analytically continued scalar
formulas.  The final mapping as numerically evaluated in the
data deposited with Ref.~\cite{SAK2026} instead uses a
nonnegative-curvature cutoff, and has a distinct accuracy test in the main-text four-coordinate benchmark.

As a regression check, at the off-stationary caustic point of the
asymmetric benchmark the independently evaluated conditions
$\cos\eta=0$, $\sin(2\eta)=0$, the lowest Dirichlet fluctuation
eigenvalue $\lambda_1=0$, and $1/\Xi=0$ agree with
$\beta_c=2.7116988514311098$ to within one double-precision ulp.  The calculation also reproduces $\kappa_{\min}=-1.3421987532$ and
$|\nabla V|=0.500060$ at that point.  The agreement checks the implementation of algebraically equivalent
conditions; the four roots are not independent physical measurements.

Reference~\cite{SAK2026} is publicly accompanied by a University of
Cambridge data record~\cite{SAKdata2026}, whose Supplemental-Information
datasets
explicitly distinguish the bare, renormalized, and final mapped local-
harmonic variants.  We use that record for the stage nomenclature and, in
Sec.~\ref{sec:source_final_mapping}, directly reproduce
six original final-mapping numerical curves.
Table~\ref{tab:ref15_identity} above is a separate
internal algebraic consistency check.
The scalar identification and consistency check establish the
$[\det\Xi]^{+1/2}$ prefactor convention and the precise method identity
used throughout the present manuscript.

\section{Reconstruction of the original final-mapping data}
\label{sec:source_final_mapping}

The final-mapping rule tested in the separable interacting benchmark
is reconstructed from the Cambridge data collection of Sadhasivam, Althorpe, and
Kapil~\cite{SAK2026,SAKdata2026}.  In its deposited
\texttt{manu\_data/FIG3} directory, the six double-well
final-mapping curves correspond to
\begin{equation}
V(x)=-\tfrac12 x^2+\tfrac14 g x^4+\tfrac1{16g},
\qquad
g\in\{0.1,0.5\},
\end{equation}
at $\beta=0.1,1,10$ with $M=\hbar=1$.
The minima satisfy $x^2=1/g$, with
$V_{\min}=-3/(16g)$ for the literal formula above.

Each deposited normalized mapped curve is reproduced by
\begin{equation}
P_{\mathrm{map}}(x)\propto\sqrt{\Xi(x)}
\exp\left[-\beta \left(V(x)+\frac{3}{16g}\right)\Xi(x)\right],
\quad
\Xi(x)=\frac{\tanh a(x)}{a(x)},\quad
a(x)=\frac{\beta}{2}\sqrt{\max[0,V''(x)]}.
\label{eq:sm_source_faithful_map}
\end{equation}
The continuous limit $\Xi=1$ is imposed at $a=0$.
The maximum absolute pointwise discrepancy over all six published
curves is $1.48\times10^{-12}$, using the deposited
1000-point coordinate arrays.  Neither analytic continuation by
$\tan a$ in the negative-curvature region nor use of the
unshifted double-well energy reproduces these curves.
The reconstruction identifies the \emph{numerical procedure}
represented by the deposited data; the algebraic mapping
and its nonnegative-curvature cutoff remain conceptually
distinct from existence of the underlying unmodified
quadratic Gaussian.

The normalized final-mapping density depends on the potential's
energy origin.  For a constant $C$,
\begin{equation}
P_C(x)=
\frac{P_0(x)e^{-\beta C\Xi(x)}}
{\int ds\,P_0(s)e^{-\beta C\Xi(s)}}.
\label{eq:sm_map_energy_shift}
\end{equation}
Thus normalized mapped probabilities are energy-origin dependent
whenever $\Xi(x)$ varies.  We fix the energy origin explicitly
at $V_{\min}=0$ for all separable final-mapping comparisons.
This is the convention that reconstructs the deposited double-well
curves.

\section{Independent exact four-coordinate electron--hole benchmark}
\label{sec:sm_exact_interacting_4d}

For the four-coordinate separable Hamiltonian of the main text,
the mass-weighted center of mass and each relative coordinate
separate exactly:
\begin{equation}
H=H_{R_x}^{\rm HO}+H_{R_y}^{\rm HO}
+H_{\rho_x}^{\rm rel}+H_{\rho_y}^{\rm rel}.
\end{equation}
The coordinate transformation has Jacobian with unit absolute
determinant; the normalized center-of-mass factors are harmonic
and therefore exact both for the quantum density and the local
mapped approximation.  The full four-coordinate $L^1$ discrepancy
is accordingly an integral over the \emph{product} of the two
relative-coordinate densities, not a single marginal error.

\paragraph*{Direct four-coordinate pre-mapping reduction test.}
For 100 sampled configurations at each $T=27$, 40 and 50 K,
the unmodified pre-mapping log-weight calculated from the full
original-particle $4\times4$ mass-weighted Hessian agrees with
the product of two relative scalar factors and two harmonic
COM factors.  The maximum absolute log-weight differences are
$1.42\times10^{-13}$, $1.47\times10^{-14}$ and
$7.11\times10^{-15}$, respectively.

Two independent diagonalization methods were used for the
anharmonic relative-coordinate density: (i) a symmetric
finite-difference second derivative with Dirichlet boundaries
at $|\rho|=40$ nm and step $0.02$ nm; (ii) a 224-state
orthonormal harmonic-oscillator basis with 896-node
Gauss--Hermite quadrature of the relative interaction.
Their normalized 1D quantum thermal densities agree within
$1.43\times10^{-6}$ ($T=27$ K),
$1.33\times10^{-6}$ ($40$ K), and
$1.23\times10^{-6}$ ($50$ K) in $L^1$.
The basis convergence at 40 K improves from
$6.36\times10^{-7}$ (160 to 192 states) to
$1.98\times10^{-7}$ (192 to 224 states).
The highest retained state has negligible Boltzmann weight.

\begin{table}[htbp]
\caption{Independent exact four-coordinate quantum benchmark.
All numbers are \emph{full 4D} normalized-density $L^1$ errors.
The unmodified pre-map uses the first analytic-continuation branch
for negative mass-weighted curvature; the control clips
negative curvatures to zero; the final map uses the rule
reconstructed from the deposited 1D data of
Ref.~\cite{SAKdata2026}.  $\zeta_{\max}$ is always evaluated
on the unclipped Hessian.  The two final columns differ only in the
additive energy-origin convention and correspond to the two
final-mapping curves in main-text Fig.~5.}
\label{tab:sm_exact4d_mapping}
\centering
\begin{tabular}{cccccc}
\toprule
$T$ (K) & $\zeta_{\max}$ & Pre-map analytic & Pre-map clipped &
Final map, $V_{\min}=0$ & Final map, $V$ unshifted\\
\midrule
27 & 0.974931 & 1.998514 & 1.523706 & 0.903097 & 1.492391\\
30 & 0.877438 & 1.953041 & 1.221292 & 0.818249 & 1.401762\\
36 & 0.731198 & 1.334444 & 0.754035 & 0.666978 & 1.221511\\
40 & 0.658078 & 0.846133 & 0.559127 & 0.580569 & 1.107910\\
50 & 0.526463 & 0.350926 & 0.313539 & 0.410244 & 0.858735\\
65 & 0.404971 & 0.173520 & 0.184250 & 0.249601 & 0.578674\\
\bottomrule
\end{tabular}
\end{table}

In this separable model, the minimum of each relative potential is $V_{\rho,\min}=-g/D=-0.020$ eV.
At $T=40$ K, clipping the curvature but leaving the
potential origin at $V_{\rho,\min}=-0.020$ eV gives
mapped $D_{L^1}^{(4)}=1.107910$, whereas the
minimum-zero convention gives $0.580569$.
The $L^1$ distance \emph{between} these two normalized mapped
four-coordinate distributions is $1.442457$.
The exact continuum quantum density is invariant under
the same constant energy shift, as verified by a separate
spectral diagonalization.

The response identity
\[
\frac{d}{dC}\langle\rho^2\rangle_C
=-\beta\operatorname{Cov}_{P_C}(\rho^2,\Xi)
\]
was tested independently for the clipped mapping at
$T=40$ K, with values $-777.085093435$ and
$-777.085093429$ nm$^2$/eV from analytic covariance and
symmetric finite differences, respectively.

\section{BLK quantum reference and coupled PI-QMC convergence}
\label{sec:sm_blk_ladder}

The confined BLK benchmark uses the harmonic one-body potentials
specified in the main text, with
$\hbar\omega=6$ meV and the analytic BLK interaction
($D=0.60$ nm, $\kappa=4.945$,
$r_0^{(e)}=4.479911$ nm,
$r_0^{(h)}=3.493451$ nm).
The two-particle Hamiltonian separates into an analytic
harmonic center of mass and a relative radial Hamiltonian.
We diagonalize the latter by a symmetric finite-volume
angular-momentum expansion.  At $T=20$ K we integrate its
canonical radial probability over the Gaussian-invalid annulus
bounded by $\rho_{\rm in}=0.52852417$ nm and
$\rho_{\rm out}=14.18232041$ nm.

The continuum radial-grid convergence of the exact occupation is
\begin{equation}
\begin{array}{c|c}
\Delta\rho\ \mathrm{(nm)} &p_{\rm inv}^{\rm QM}\\ \hline
0.04 & 0.928568124\\
0.02 & 0.928620782\\
0.01 & 0.928641937\\
0.005 & 0.928644660
\end{array}
\end{equation}
The final grid refinement changes the occupation by
$2.72\times10^{-6}$, approximately two orders of magnitude
smaller than the measured PI-QMC chain-level confidence-interval
widths at $P=2048$ and 4096.  No particular asymptotic
power law is inferred from the radial-grid sequence.
The reference potential-energy expectation is
$\langle V_{\mathrm{BLK}}\rangle=-0.130920635$ eV and
$\langle\rho^2\rangle=5.32746959$ nm$^2$.

\paragraph*{Hessian-clipped pre-mapping density.}
To obtain a normalizable control for this model, we clip negative
radial and tangential Hessian curvatures to zero in both $\Xi_\beta$ and
$\Phi_\beta$, using their regular limits.
The harmonic COM factor is exact. Because the relative distribution
is isotropic, the full-density $L^1$ error equals the radial error
with measure $2\pi\rho\,d\rho$.
At $\Delta\rho=0.01$ and $0.005$ nm, these
errors are $1.99487$ and $1.99707$.
The finer grid gives $\langle\rho^2\rangle=0.28356$
nm$^2$ versus the quantum $5.32747$ nm$^2$.
Varying the derivative step by a factor $0.5$--$4$
changes the finer-grid $L^1$ by less than
$1.2\times10^{-7}$. This is a pre-mapping control, not a final-mapping calculation.

We used the validated coupled two-ring PI-QMC staging sampler
without altering the interaction or the primitive action.
For $P=64$--1024, eight independent chains per $P$
each accumulated 120000 sweeps, discarded 30000 sweeps,
and stored a configuration every 40 sweeps.
For $P=2048$ and 4096, eight independent chains per $P$
each accumulated 240000 sweeps, discarded 60000 sweeps,
and stored a configuration every 80 sweeps.
The estimator averages the indicator
$\Theta[\zeta(\mathbf r_e,\mathbf r_h)-1]$
over matched electron--hole imaginary-time slices.
Uncertainty is estimated from independent chains, not from
individual correlated beads.

\begin{table*}[t]
\caption{Full two-particle PI-QMC validation for the harmonic BLK
Hamiltonian at 20 K.  Each interval is the two-sided 95\%
Student-$t$ interval from eight independent chain means.
The occupation-difference column uses the refined quantum
reference $p_{\rm inv}^{\rm QM}=0.928644660$ at
$\Delta\rho=0.005$ nm (radial-grid convergence above).
Separately, $D_{L^1}^{\mathrm{rad}}$ compares pooled radial
histograms with the quantum density on the
$\Delta\rho=0.01$ nm grid; it is a radial-marginal,
not a full four-coordinate, density discrepancy.}
\label{tab:sm_blk_p_ladder}
\centering
\begin{tabular}{ccccc}
\toprule
$P$ & $p_{\rm inv}^{(P)}$ & 95\% chain CI &
$p_{\rm inv}^{(P)}-p_{\rm inv}^{\rm QM}$ &
$D_{L^1}^{\mathrm{rad}}$\\
\midrule
64 & 0.889036 & [0.888296,0.889777] & -0.039608 & 0.136870\\
128 & 0.916638 & [0.916085,0.917190] & -0.012007 & 0.039156\\
256 & 0.925502 & [0.925196,0.925809] & -0.003142 & 0.010604\\
512 & 0.927077 & [0.926692,0.927463] & -0.001567 & 0.005848\\
1024 & 0.927992 & [0.927461,0.928524] & -0.000652 & 0.003723\\
2048 & 0.928680 & [0.928454,0.928905] & +0.000035 & 0.001929\\
4096 & 0.928508 & [0.928154,0.928862] & -0.000137 & 0.001716\\
\bottomrule
\end{tabular}
\end{table*}

The pooled radial-density error is compared with the whole-chain
residual-bootstrap null distribution.  At $P=2048$ the observed
radial $D_{L^1}=0.001929$ has null median $0.00163$ and
95\% null interval $[0.000795,0.003636]$.
At $P=4096$ the measured $0.001716$ has null median
$0.00154$ and interval $[0.000681,0.003465]$.
The corresponding null upper-tail probabilities are $0.3457$
and $0.4041$.  The radial marginal is statistically consistent with the quantum
reference at the measured sampling scale; this test does not assess
the full four-coordinate density.

The smooth observables provide a separate check.
For $P=2048$,
$\langle\rho^2\rangle=5.31262\pm0.01764$ nm$^2$
and $\langle V_{\mathrm{BLK}}\rangle
=-0.13097362\pm0.00007511$ eV;
for $P=4096$,
$\langle\rho^2\rangle=5.30545\pm0.01405$ nm$^2$
and $\langle V_{\mathrm{BLK}}\rangle
=-0.13100987\pm0.00007788$ eV.
Uncertainties are SEMs across independent chains.
The exact quantum results lie within the respective
Student-$t$ intervals at both high resolutions.
No $P^{-2}$ convergence law is imposed on the
discontinuous invalid-region indicator.

\begin{figure}[tb]
\centering
\includegraphics[width=0.94\textwidth]{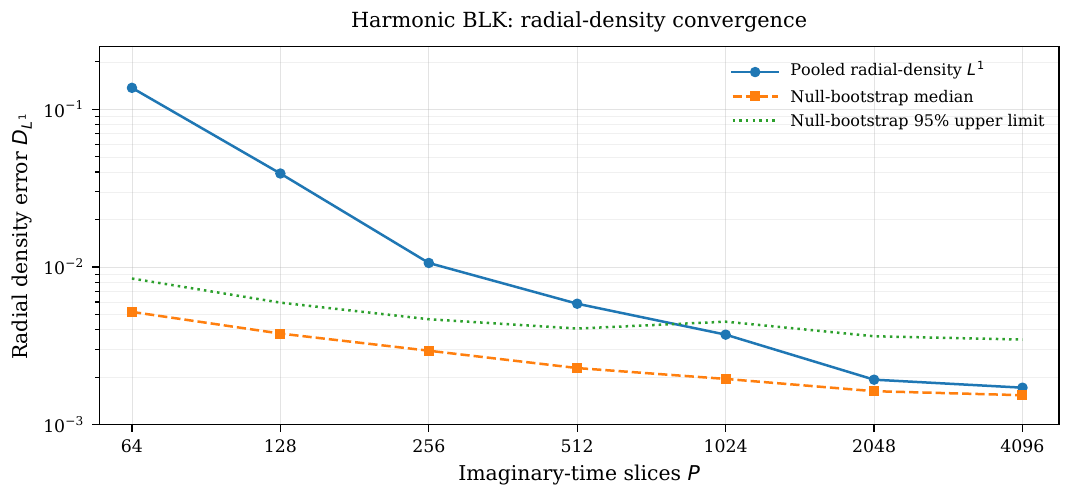}
\caption{\label{fig:sm_blk_L1}
Radial-marginal density error of the harmonic BLK pair
at increasing imaginary-time resolution.  The measured
pooled PI-QMC $L^1$ error is compared with the median and upper
endpoint of the central 95\% null interval from a centered
whole-chain residual bootstrap. The null statistics quantify the
histogram sampling floor, rather than bead-level uncertainty.}
\end{figure}

\section{Reproducibility of the interacting benchmarks}
\label{sec:sm_reproducibility}

The interacting benchmarks were generated and checked in an
isolated analysis tree, without modifying the original
periodic-moir\'e production Hamiltonian.  The version 1.1
package contains the exact-reference density and metadata,
the numerical mapping comparisons, the two-body sampler
source files, submission scripts, 56 individual JSON summaries,
56 compressed histogram/trace files, and analysis scripts.
The public data package is the numerical-data ZIP
attached to Zenodo version \texttt{1.1},
\url{https://doi.org/10.5281/zenodo.24293468},
in the pre-existing archival series
(concept DOI \url{https://doi.org/10.5281/zenodo.22668089}).
It includes the 23 files preserved from the preceding
archival version as well as the additional validation ZIP.
After extracting the numerical ZIP, the command
\texttt{python revision\_data/verify\_archived\_revision\_results.py}
recomputes the ensemble statistics from 56 individual chains,
checks the exact-reference radial histograms, and validates
the six four-coordinate mapping rows.
The central and coupled soft-Coulomb benchmarks, original-coordinate
Hessian checks,
scalar clipped final-mapping controls, and per-chain
occupation inputs are published in version \texttt{1.2}
of the same record:
\url{https://doi.org/10.5281/zenodo.24449033},
in \texttt{EW12582\_SOFT\_COULOMB\_VALIDATION\_v1.2.zip}.
The \texttt{v1.2} verifier checks central soft-Coulomb
cases and the unmodified coupled 40\,K density.
All six temperatures in Table~S17 (including 30 and 36\,K),
the coupled and BLK clipped pre-mapping controls,
and their executable checks are now public in Zenodo
\texttt{v1.3}, \url{https://doi.org/10.5281/zenodo.24514425},
within \path{EW12582_ADDITIONAL_REVISION_CONTROLS_v13_FOR_ZENODO.zip}.
After extracting the archive, run
\texttt{auxiliary/extra\_benchmark\_controls\_20261123.py}.

\paragraph*{Separable-model source data and continuum benchmarks.}
The script \texttt{audit\_ref15\_author\_data\_and\_4d.py}
compares the six \texttt{FIG3} source curves from the
Cambridge record~\cite{SAKdata2026} with the clipped
minimum-zero final mapping, and diagonalizes each relative
Hamiltonian using 224 oscillator basis states and
896-point Gauss--Hermite quadrature.  The independent
finite-difference calculation uses $\Delta\rho=0.02$ nm
and $|\rho|<40$ nm.  No random seed is involved
in either spectral calculation or mapping comparison.
The recorded outputs are
\texttt{ref15\_author\_data\_and\_4d\_independent\_audit.json}
and \texttt{independent\_HO\_author\_mapping\_T\{27,40,50\}.npz}.
The deposited reference data are cited using their repository DOI.

\paragraph*{BLK PI-QMC and independent radial quantum reference.}
The script \texttt{exact\_interacting\_4d\_reference.py}
produces the radial continuum quantum data.
The coupled PI-QMC uses
\texttt{run\_pimc\_blk\_caustic\_ladder.py}
with the same BLK interaction table and two-body
staging kernels in the isolated \texttt{numerics/tmd\_pimc}
package.  Each bead count uses eight independent random
seeds.  For $P\in\{64,128,256,512,1024\}$, let
$i=8k+j$, where $k=0,\ldots,4$ indexes those bead counts
in the stated order and $j=0,\ldots,7$ indexes the chain.
The seed is $202611140+i$.  Each run has 120000
sweeps, 30000 discarded sweeps and storage every
40 sweeps.  For $P\in\{2048,4096\}$, use
$i=8k+j$ with $k=0,1$ and the same $j$ range;
the seed is $202611600+i$.  Each run has 240000
sweeps, 60000 discarded sweeps and storage every
80 sweeps.  The Slurm arrays run at most four single-core chains concurrently.
Chain means are aggregated after all runs finish.

The scripts
\texttt{analyze\_lumi\_blk\_ladder.py} and
\texttt{analyze\_lumi\_blk\_high\_p.py}
compute independent-chain Student-$t$ intervals
and a centered whole-chain residual bootstrap for
radial-marginal histogram discrepancies.
The summary tables are
\texttt{PRE\_BLK\_P\_LADDER\_SUMMARY.json},
\texttt{PRE\_BLK\_HIGH\_P\_SUMMARY.json}, and
\texttt{PRE\_BLK\_ALL\_P\_COMBINED.json}.
The simulation package uses the primitive two-body
ring-polymer action and retains the original JIT
staging and global moves; no smooth $P^{-2}$ law is
imposed on the discontinuous invalid-region indicator.

\section{Scalar three-stage double-well control}
\label{sec:sm_historical_1d}
We compare the bare, renormalized
pre-mapping and formally continued scalar mapped expressions
against converged one-dimensional quantum position densities
for the double well
$V(x)=-x^2/2+gx^4/4+1/(16g)$, with $M=\hbar=\omega=1$.
For this potential, $\min_x V=-3/(16g)$ and
the first local Gaussian caustic is $\beta_c=\pi$,
so $\zeta_{\max}=\beta/\pi$.
Exact densities were calculated by finite-difference
Hamiltonian diagonalization: the production grids
were $[-14,14]$ with $\Delta x=0.004$ ($g=0.1$)
and $[-10,10]$ with $\Delta x=0.0035$ ($g=0.5$),
retaining 500 eigenstates.  At $\beta=3.10$,
coarser-grid checks changed the exact energy
by at most $1.2\times10^{-6}$ and every reported
$L^1$ error by less than $2\times10^{-6}$.
The formal tangent controls use $\Xi=\tan\eta/\eta$.
In the clipped pre-map, both $\Xi_\beta$ and
$\Phi_\beta$ use the nonnegative-curvature cutoff,
while the source-reconstructed final mapping uses
Eq.~\eqref{eq:sm_source_faithful_map} and $V_{\min}=0$.
Halving the grid spacing and extending the domain by two units
change the clipped final-map $L^1$ errors by at most $1.2\times10^{-6}$
and the clipped pre-map errors by at most $1.3\times10^{-6}$.

\begin{table}[H]
\caption{Scalar double-well normalized-density $L^1$ errors.
The two pre-mapping prescriptions differ only by their
negative-curvature treatment. The clipped pre-map applies
the cutoff to both $\Xi_\beta$ and $\Phi_\beta$, including
$\Phi_\beta(0)=-\beta^2/12$ for $M=\hbar=1$.
The two tangent-mapping columns use formal analytic continuation.
The clipped final-mapping column uses the prescription reconstructed
from Ref.~\cite{SAK2026}, with $V_{\min}=0$. All columns use the same quantum reference.}
\label{tab:sm_historical_1d}
\centering
\scriptsize
\setlength{\tabcolsep}{2.1pt}
\begin{tabular}{ccccccccc}
\toprule
$g$ & $\beta$ & $\zeta_{\max}$ &
Bare & Pre (tan) & Pre (clip) & Map (tan,$V$) &
Map (tan,$V_{\min}=0$) & Final (clip)\\
\midrule
0.1 & 1.00 & 0.3183 & 0.01260 & 0.03663 & 0.04069 & 0.06718 & 0.07470 & 0.06240\\
0.1 & 2.50 & 0.7958 & 0.18960 & 0.02637 & 0.04022 & 0.44253 & 0.18866 & 0.17453\\
0.1 & 3.00 & 0.9549 & 0.37060 & 0.09365 & 0.05205 & 0.57532 & 0.20464 & 0.19583\\
0.1 & 3.10 & 0.9868 & 0.46742 & 0.15355 & 0.05972 & 0.60241 & 0.20728 & 0.19931\\
0.5 & 1.00 & 0.3183 & 0.02767 & 0.05371 & 0.06307 & 0.03982 & 0.08487 & 0.08567\\
0.5 & 2.50 & 0.7958 & 0.25686 & 0.08720 & 0.20517 & 0.09529 & 0.39962 & 0.27503\\
0.5 & 3.00 & 0.9549 & 0.49393 & 0.08663 & 0.25120 & 0.21538 & 0.55579 & 0.33963\\
0.5 & 3.10 & 0.9868 & 0.64827 & 0.23812 & 0.25996 & 0.26234 & 0.57842 & 0.35236\\
\bottomrule
\end{tabular}
\end{table}

The normalized bare and renormalized pre-mapping densities are invariant
under an additive shift of $V$, whereas the final mapping
is not when $\Xi(x)$ varies [Eq.~\eqref{eq:sm_map_energy_shift}].
The clipped final mapping has larger $L^1$ error than
the clipped pre-map at all eight points. At $g=0.5$,
$\beta=3.10$, they yield $0.35236$ and $0.25996$,
respectively, at $\zeta_{\max}=0.9868$.
The comparison of the two clipped prescriptions isolates the effect
of the final energy substitution from that of the curvature cutoff.
The tangent-continued renormalized pre-map
has error $0.23812$ at that point and represents a
different negative-curvature prescription.
Reference~\cite{SAK2026} reports good agreement for potentials
with harmonic support and notes errors for the pure quartic and the
shallow double well. Its deposited double-well curves use
$\beta=0.1$, $1$, and $10$. Our comparison includes the two shared
$\beta=1$ state points and six additional points at
$\beta=2.50$, $3.00$, and $3.10$, all below $\beta_c=\pi$.
Clipping does not alter the zero-mode boundary ($\zeta=1$) of
the original, unmodified Gaussian.
The clipped pre-map results and executable refinement check are
archived in Zenodo version~1.4 (\url{https://doi.org/10.5281/zenodo.24543164}),
in \path{EW12582_S15_CLIPPED_PREMAP_VALIDATION.zip};
see the archive README for reproduction commands.

\section{Central and COM--relative coupled soft-Coulomb accuracy benchmarks}
\label{sec:sm_coupled_soft}

Both soft-Coulomb Hamiltonians use the main-text
Hamiltonian $\hat H_{\rm c}$ (Sec.~VIII B), with
$m_e=0.58m_0$, $m_h=0.36m_0$, $g=0.08$ eV nm
and $D=4$ nm.  In the following, $M=m_e+m_h$,
$\mu=m_em_h/M$, and $\epsilon_a=\hbar\omega_a$.
The transformed potential is
\begin{equation}
V=\frac{K_R}{2}R^2+\frac{K_\rho}{2}\rho^2+
K_\times\mathbf R\cdot\boldsymbol\rho+U(\rho),
\quad U=-\frac{g}{\sqrt{\rho^2+D^2}},
\end{equation}
where $K_R=m_e\omega_e^2+m_h\omega_h^2$,
$K_\rho=\mu(m_h\omega_e^2+m_e\omega_h^2)/M$,
and $K_\times=\mu(\omega_e^2-\omega_h^2)$.
The radial and tangential mass-weighted Hessians in a
frame aligned with $\boldsymbol\rho$ each have the form
\begin{equation}
W_j=\begin{pmatrix}
K_R/M & K_\times/\sqrt{M\mu}\\
K_\times/\sqrt{M\mu} & (K_\rho+u_j)/\mu
\end{pmatrix},
\quad u_r=U'',\quad u_t=U'/\rho .
\end{equation}
The eigenvalues of these two blocks are exactly the four
eigenvalues of the original particle-coordinate Hessian.
Since $U'/\rho\ge0$ and the minimum of $U''$ is
$-2g/[(5/2)^{5/2}D^3]$ at $\rho=\sqrt{3/2}D$,
the minimum eigenvalue over configuration space is attained in the
radial block at that separation. Increasing its interaction-curvature
entry adds a positive semidefinite matrix and cannot lower its
smallest eigenvalue.  This proves the
global pre-caustic status without relying on a finite
spatial scan.

\paragraph*{Equal confinement (central relative problem).}
For $\epsilon_e=\epsilon_h=6$ meV, the identical normalized
COM factors integrate to unity in the full four-coordinate
$L^1$ integral.  Both relative densities
are functions only of $\rho$, so integration over
the relative angle reduces the full discrepancy exactly
to the radial probability discrepancy, including its
$2\pi\rho$ measure.  The radial Hamiltonian is diagonalized
in angular sectors with cell-centered finite volumes
on $[0,50]$ nm ($|m|\le18$, 28 radial states per sector).
At $T=27$ K, successive spacings $0.01$, $0.005$,
$0.0025$ and $0.00125$ nm resolve the sharply concentrated
SPLH density; the last two errors are $1.9333272$ and
$1.9333226$.  At $40$ K the final spacing is $0.005$ nm,
giving $0.7292699$; the exact radial cell probabilities
change by $7.15\times10^{-7}$ in $L^1$ after refinement
from $0.01$ nm.  An independent oscillator-basis
diagonalization with generalized Gauss--Laguerre
interaction matrix elements agrees with the finite-volume
radial probability to $1.70\times10^{-5}$ and
$5.45\times10^{-5}$ at $27$ and $40$ K respectively
(on their archived comparison grids).
At 100 test configurations, the full original-coordinate
$4\times4$ SPLH log weight and the exact COM--relative
factored evaluation agree within $1.70\times10^{-12}$.

The 48 retained two-ring PI-QMC runs cover $P=64,128,256$
at both temperatures, with eight independent seeds per
$(T,P)$. The same eight seeds are reused across $P$ at
fixed temperature; no cross-resolution uncertainty pooling
is performed. Each run has 85000 native iterations,
20000 discarded iterations and storage every 10 iterations.
The seed ranges are 721001--721008 (27 K) and
741001--741008 (40 K).  Each
eight-chain ensemble is compared with the numerical
quantum reference integrated on the same $0.5$ nm radial
bins, by fractional cell integration.  The centered
whole-chain residual bootstrap uses 60000 replicates
and the finite-sample factor $\sqrt{8/7}$; its seed is
$110000+T+P$.  The six histogram discrepancies are compared with their respective
central 95\% null intervals.
At $P=64,128,256$, the observed discrepancies are,
respectively, $0.00402,0.00280,0.00735$ at 27 K
and $0.00969,0.00331,0.00466$ at 40 K.
Their corresponding centered whole-chain null 95\% intervals are
$[0.00130,0.00630]$, $[0.00158,0.00874]$,
$[0.00140,0.01146]$ (27 K) and
$[0.00254,0.01406]$, $[0.00195,0.01436]$,
$[0.00179,0.01171]$ (40 K).
Each observed discrepancy lies within its null interval.
On the same bins the SPLH errors are $1.86276$ and $0.72839$.
These stochastic tests assess the radial marginal, not the full
joint density, and do not establish $P\to\infty$ convergence for
all observables. The independent spectral comparison supplies the
full-density accuracy result.

\paragraph*{Unequal confinement (coupled four-coordinate problem).}
For $\epsilon_e=8$ and $\epsilon_h=5$ meV at $40$ K,
the coupling coefficient $K_\times$ is nonzero.
The full Hamiltonian is represented in two two-dimensional oscillator
bases with frequencies obtained
from $K_R/M$ and $K_\rho/\mu$.  The relative interaction
matrix uses generalized Gauss--Laguerre quadrature
within relative angular-momentum sectors.  The
$\mathbf R\cdot\boldsymbol\rho$ term couples sectors
while conserving total angular momentum.  States have
total oscillator excitation at most $N$.  Positive
and negative total angular momenta have equal thermal
weights.  The largest $N=30$ basis has 46376 states
before symmetry decomposition.
An independent Cartesian oscillator representation,
with Gauss--Hermite interaction matrix elements and
the same total cutoff, checks the spectrum and the
joint density without using circular ladder operators
or radial basis functions.  At $N=14$ the two
ground energies differ by $2.77\times10^{-11}$ eV.
At $N=22$ they differ by $2.68\times10^{-12}$ eV;
the joint diagonal thermal densities agree over 440
test configurations to $1.64\times10^{-9}$ of the
largest sampled reference density.

The joint probability is integrated in $(R,\rho,\theta)$,
where $\theta$ is the angle between the COM and relative
vectors.  The overall rotation integrates out exactly;
the integration measure includes $R\rho$ and the
relative angle is retained.  Radial Gauss--Legendre
quadrature spans $[0,32]$ and $[0,48]$ nm for $R$ and
$\rho$; the angular quadrature is uniform over $2\pi$.
For $N=30$, with 112 radial nodes per coordinate and 96 angular
nodes, the unrenormalized spectral integral
is $0.9999999842$, and the excluded thermal weight
of retained-basis states above $0.09$ eV relative to
the ground state is $9.89\times10^{-10}$.
The changes in the reference probability $L^1$ on
the common 80-node grid from $N=22$ to 26 and
26 to 30 are $0.00105$ and $0.000605$.
These provide numerical convergence estimates rather
than a rigorous infinite-basis error bound.
With $g=0$ and the unequal frequencies, the analytical
product of particle harmonic densities agrees with
SPLH to $6.6\times10^{-16}$ and with the $N=20$
spectral result to $1.3\times10^{-7}$.
At 18848 structured test points for $g\ne0$,
the normalized probabilities from the full original
particle Hessian and the two rotated blocks agree to
$1.7\times10^{-15}$ in $L^1$.
All comparisons use the specified pre-mapping
functional without fitted parameters.

\paragraph*{Hessian-clipped coupled pre-mapping control.}
On the same full quantum grids, clipping negative radial and
tangential Hessian eigenvalues in both $\Xi_\beta$ and $\Phi_\beta$
gives $D_{L^1}^{(4)}=0.543370$, 0.543941, 0.544278
and 0.547140 for $(N,N_{\rm rad})=(22,80)$, (26,80),
(30,80) and (30,112), respectively (96 angles at the finest grid).
The finest-grid mixed moment is $-0.87594$ nm$^2$
versus exact $-6.04434$ and unmodified $+1.09868$;
the relative second moment is 26.1445 versus exact
46.0979 nm$^2$. The $N=30$ quadrature change in $L^1$
is 0.0028625.  At 40 K clipping corrects the correlation sign,
while the full-density error remains $0.547140$.

\begin{table}[H]
\caption{Coupled soft-Coulomb model: joint density error
as a function of the total oscillator cutoff and integration
quadrature. Radial nodes are per radius. The last two
rows vary quadrature at the same $N$.}
\label{tab:sm_coupled_soft_convergence}
\centering
\begin{tabular}{rrrrr}
\toprule
$N$ & Radial nodes & Angular nodes & $D_{L^1}^{(4)}$ &
$\langle \mathbf R\cdot\boldsymbol\rho\rangle_{\rm QM}$ (nm$^2$)\\
\midrule
14 & 64 & 64 & 0.758558 & -6.04725\\
18 & 64 & 64 & 0.760918 & -6.04536\\
22 & 80 & 80 & 0.761846 & -6.04470\\
26 & 80 & 80 & 0.762499 & -6.04445\\
30 & 80 & 80 & 0.762813 & -6.04434\\
30 & 112 & 96 & 0.762897 & -6.04434\\
\bottomrule
\end{tabular}
\end{table}

\begin{table}[H]
\caption{Coupled soft-Coulomb temperature scan for unequal
electron and hole confinement, $\hbar\omega_e=8$ meV and
$\hbar\omega_h=5$ meV.
Both $L^1$ errors use the full joint density; clipped
pre-mapping modifies both $\Xi_\beta$ and $\Phi_\beta$.
$\zeta_{\max}$ uses the unmodified Hessian.
$N$ is the total oscillator cutoff ($N=26$ at 27 and 65 K,
$N=30$ at 40 K, and $N=22$ at 30, 36 and 50 K).
Finite-basis checks are not rigorous continuum error bounds.}
\label{tab:sm_coupled_soft_T_scan}
\centering
\small
\begin{tabular}{rrrrrrrr}
\toprule
$T$ (K) & $N$ & $\zeta_{\max}$ &
$L^1_{\rm pre}$ & $L^1_{\rm clip}$ &
\multicolumn{3}{c}{$\langle\mathbf R\cdot\boldsymbol\rho\rangle$
 (nm$^2$)}\\
\cmidrule(lr){6-8}
&&&&& QM & Pre & Clip\\
\midrule
27 & 26 & 0.972 & 2.000 & 1.229 & -3.93 & 156.80 & +6.89\\
30 & 22 & 0.875 & 1.805 & 1.046 & -4.33 & +27.00 & +4.20\\
36 & 22 & 0.729 & 1.109 & 0.701 & -5.29 & +5.08 & +0.83\\
40 & 30 & 0.656 & 0.763 & 0.547 & -6.04 & +1.10 & -0.88\\
50 & 22 & 0.525 & 0.384 & 0.337 & -8.26 & -3.88 & -4.55\\
65 & 26 & 0.404 & 0.199 & 0.185 & -12.30 & -9.56 & -9.91\\
\bottomrule
\end{tabular}
\end{table}

At $27$ K, near the Gaussian pole, the unmodified
pre-map yields $\langle\mathbf R\cdot\boldsymbol\rho\rangle
=+156.80$ nm$^2$ and $\langle R^2\rangle=1007.87$
nm$^2$, versus quantum values $-3.93$ and $13.45$
nm$^2$. The near-pole approximation heavily weights
extended configurations, producing large moment errors
while the bounded density $L^1$ distance is nearly $2$.
The large positive moment is a failure of the
pre-map, not a physical quantum correlation.

At $40$ K, using the finest quadrature, the quantum and unmodified
SPLH moments, respectively, are $\langle R^2\rangle=16.1709,15.8831$
nm$^2$, $\langle\rho^2\rangle=46.0979,24.9753$ nm$^2$,
and $\langle\mathbf R\cdot\boldsymbol\rho\rangle
=-6.0443,+1.0987$ nm$^2$.  The radial marginal alone does not determine the joint-density
error; the reported $D_{L^1}^{(4)}$ also retains the COM--relative
correlation.
The exact-solver and SPLH data arrays, both independent
basis implementations, original-coordinate test,
and the 48 central-model chain summaries and histograms
are included in the accompanying soft-Coulomb extension
archive.  The archive README provides reproduction commands, and the
verification script checks the stored densities.